%% file: main.tex
\documentclass[journal]{IEEEtran}
\usepackage[T1]{fontenc}
\usepackage{mathptmx}
\usepackage{amsmath,amssymb,amsthm}
\usepackage{graphicx,booktabs,array,cite,url}
\usepackage[protrusion=true,expansion=true]{microtype}
\usepackage{balance}
\usepackage[hidelinks,bookmarksopen=true,bookmarksopenlevel=1]{hyperref}
\hypersetup{pdftitle={Signed Dihedral-Angle Rigidity of Three-Dimensional Graphs},pdfauthor={Changhuang Wan}}

\newtheorem{theorem}{Theorem}
\newtheorem{lemma}[theorem]{Lemma}
\newtheorem{proposition}[theorem]{Proposition}
\newtheorem{corollary}[theorem]{Corollary}
\theoremstyle{definition}
\newtheorem{definition}{Definition}
\newtheorem{example}{Example}
\newtheorem{remark}{Remark}
\DeclareMathOperator{\rank}{rank}
\DeclareMathOperator{\diag}{diag}
\DeclareMathOperator{\col}{col}
\DeclareMathOperator{\aff}{aff}
\DeclareMathOperator{\tr}{tr}
\DeclareMathOperator{\atan}{atan2}
\DeclareMathOperator{\dist}{dist}
\DeclareMathOperator{\im}{im}
\newcommand{\R}{\mathbb R}
\newcommand{\sphere}{\mathbb S}
\newcommand{\T}{\mathcal T}
\newcommand{\F}{\mathcal F}
\newcommand{\X}{\mathcal X}
\newcommand{\calS}{\mathcal S}
\newcommand{\Sim}{\mathrm{Sim}^{+}(3)}
\newcommand{\SO}{SO(3)}
\newcommand{\one}{\mathbf 1}
\newcommand{\RD}{R_D^{\T}}
\newcommand{\norm}[1]{\left\|#1\right\|}
\begin{document}
\title{Signed Dihedral-Angle Rigidity of Three-Dimensional Graphs}
\author{Changhuang~Wan,~\IEEEmembership{Member,~IEEE}%
\thanks{This work has been submitted to the IEEE for possible publication. Copyright may be transferred without notice, after which this version may no longer be accessible.}%
\thanks{The author is with the Department of Mechanical Engineering, City University of Hong Kong, Hong Kong SAR, China (e-mail: \href{mailto:changwan@cityu.edu.hk}{changwan@cityu.edu.hk}).}}
\markboth{Preprint \textemdash{} Signed Dihedral-Angle Rigidity of Three-Dimensional Graphs}{Wan: Signed Dihedral-Angle Rigidity of Three-Dimensional Graphs}
\IEEEaftertitletext{\vspace{-3pt}}
\maketitle

\begin{abstract}
This paper investigates rigidity of three-dimensional graph frameworks
under selected signed dihedral-angle (SDA) constraints. SDAs measure
oriented angles between adjacent triangular faces and are invariant
under orientation-preserving similarities. We formulate infinitesimal
and global SDA rigidity, derive the SDA rigidity matrix, and establish
a necessary and sufficient rank condition for infinitesimal rigidity.
A construction with multiple regular realizations shows that
infinitesimal rigidity alone does not ensure global uniqueness, even
for a minimal SDA index set. For frameworks generated by nondegenerate
triangular extensions, we construct $3n-7$ independent SDA measurements
guaranteeing both infinitesimal and global rigidity. A physically
labeled face index graph represents these constraints and their derived
relations; prescribed Henneberg-I augmentations yield Laman graphs,
while information-preserving Henneberg-II substitutions generate
alternative minimal selections. A common-edge assembly result extends
globally rigid constructions beyond physical $3$-trees. As an application, an SDA-error gradient controller using
relative-position feedback locally exponentially stabilizes the
desired formation shape at fixed centroid and scale. Numerical
examples illustrate multiple realizations, reconstruction degeneracies,
and the effect of index substitution on convergence rates.
\end{abstract}

\section{Introduction}\label{sec:intro}
\IEEEPARstart{G}{raph} rigidity addresses whether geometric
measurements determine a network configuration up to the
transformations that preserve those measurements. Classical
distance rigidity has well-developed rank and graph criteria
\cite{asimow1978,laman1970} and supports distributed coordination
\cite{aspnes2006,anderson2008,oh2015}. Bearing and angle rigidity
provide related characterizations for directional and angular
constraints \cite{zhao2016,zhao2017,jing2019,chen2021,jing2022}.
In three dimensions, however, local angular measurements may
refer to different geometric objects and require different
compatibility conditions.

A signed dihedral angle (SDA) is the oriented angle between
two triangular faces about their common edge, or \emph{hinge}.
It is invariant under orientation-preserving similarities;
reflection reverses its signed component. Unlike planar
signed angles, distinct SDA measurements involve potentially
different hinge axes, themselves determined by the unknown
configuration. Both the physical graph and the selected face
pairs must therefore enter the rigidity analysis.

Related work addresses distinct angular representations.
Paill\'e et al.\ \cite{paille2015} study unsigned intra-tetrahedral
dihedral angles for volumetric-mesh compatibility and reconstruction;
Amenta and Rojas \cite{amenta2020} investigate dihedral rigidity of
triangulated surfaces. Chen and Cao \cite{chen2023} study incident-ray
angles in three-dimensional formations, whereas Huang and Jing
\cite{huang2025} establish a planar signed-angle Laman characterization.
Here we study \emph{selected, orientation-aware} face-pair constraints
on graph-induced triangular cliques, which need not form a tetrahedral
mesh. Their configuration-dependent hinge directions and face-normal
compatibility motivate a physically labeled index-graph construction.

This paper addresses three connected questions. First, how can
infinitesimal and global rigidity be characterized for selected
SDA measurements, and when do locally regular selections admit
more than one global realization? Second, can one choose a
minimal set of $3n-7$ independent constraints that also
guarantees global determination up to a proper similarity?
Third, what physically labeled, verifiable constructions certify
these properties, and how can one replace selected measurements
without changing their shape information?

Our main contributions are as follows.
\begin{enumerate}
\item We define infinitesimal and global SDA rigidity for
three-dimensional graph frameworks, derive an analytic SDA
rigidity matrix and its rank characterization, and give exact
relations with bearing rigidity. A robust four-realization construction
shows that full differential rank need not imply global rigidity.
\item We establish minimal globally determining SDA index sets.
Any five face-pair SDAs determine a nondegenerate tetrahedron;
three properly chosen SDAs uniquely reconstruct each vertex
in a nondegenerate triangular extension. Together these results
produce $3n-7$ independent measurements ensuring both
infinitesimal and global rigidity. A common-edge assembly
principle extends this conclusion beyond spanning 3-trees.
\item We introduce physically labeled face index constructions.
Same-hinge composition and locally reconstructed SDA relations yield
a Laman index-graph augmentation; prescribed Henneberg-I operations
and information-preserving Henneberg-II substitutions provide
constructive sufficient rigidity certificates. We explain the
role of face-normal compatibility and demonstrate how
information-equivalent selections can yield different local
formation convergence rates.
\end{enumerate}

The graph condition is \emph{sufficient}: its certificate specifies a
physical construction order, face and hinge labels, and direct/derived
assignments, rather than Laman sparsity alone. Formation stabilization
illustrates the rigidity theory under explicit relative-position and
communication assumptions.

Sections~\ref{sec:model} and~\ref{sec:local} introduce the SDA
measurements and fundamental rigidity properties.
Section~\ref{sec:certificates} develops minimal selections and
labeled graph constructions. Sections~\ref{sec:control} and
\ref{sec:numerical} study formation stabilization and numerical
validation. Section~\ref{sec:conclusion} concludes. The
appendices contain tetrahedral reconstruction proofs, the
ambiguity example, and common-edge assembly. The \hyperref[sec:global]{supplementary
material} provides normalized-Gram and complete-bearing-data
results.

\emph{Notation:} $\norm{\cdot}$ denotes the Euclidean or Frobenius norm. The operators $\col$, $\diag$, $\ker$, and $\im$ denote column stacking, block diagonal assembly, kernel, and image. For $u\in\sphere^2$, $P_u=I_3-uu^\top$. The matrix $[\omega]_\times$ satisfies $[\omega]_\times x=\omega\times x$. A generic configuration lies outside a proper algebraic exceptional set relevant to the fixed graph and index set. The configuration vector $p$ is distinguished from the coordinate matrix $P\in\R^{n\times3}$ whose rows are $p_i^\top$. Write $H_c=I_n-\one\one^\top/n$ for centering. The superscript $\T$ in $R_D^\T$ denotes an index set; $\top$ denotes transpose. All vertices and measurements are labeled.

\section{Preliminaries and Problem Formulation}\label{sec:model}
The physical graph specifies the available triangular faces; the index set specifies the selected dihedral measurements. Different index sets on the same physical graph can have different rigidity properties.

\subsection{Frameworks and SDA Index Sets}
Let $G=(V,E)$ be a finite simple undirected graph, with $V=\{1,\ldots,n\}$ and $n\ge4$. A configuration is $p=\col(p_1,\ldots,p_n)\in\R^{3n}$, where $p_i\in\R^3$. The triangular cliques are
\begin{equation}
\F(G)=\{\{i,j,k\}:ij,jk,ki\in E\}.
\end{equation}
These triangular faces are defined by the graph and need not form a polyhedral surface. The admissible domain $\X_G$ is the open set consisting of configurations with nonzero physical-edge lengths and noncollinear vertices on every face in $\F(G)$. Unless stated otherwise, the target configuration also affinely spans $\R^3$.

The complete graph-induced index set $\T_D(G)$ contains one consistently oriented representative for every pair $F,F'\in\F(G)$ with $|F\cap F'|=2$. A selected set is $\T\subseteq\T_D(G)$. The representative $\sigma=(i,j;k,l)$ identifies the shared edge $ij$, called the hinge, and faces $ijk,ijl$. Reversing a representative changes only the convention for the same physical measurement. An SDA framework is specified by the triple $(G,p,\T)$: the physical graph specifies which measurements are available, while $\T$ specifies which are imposed.

\begin{definition}[SDA index graph]
The face index graph $G_D(\T)$ has vertex set $\{a_F:F\in\F(G)\}$ and an edge $a_Fa_{F'}$ for each selected SDA between $F$ and $F'$. Each index edge carries its physical hinge $F\cap F'$.
\end{definition}
The \emph{active face index graph} is the subgraph induced by
faces used in a specified construction. For a spanning 3-tree
inside a larger physical graph, the Laman augmentation below
refers to this active graph, not to unused triangular cliques
of the full physical graph.

We use triangle cliques to define measurement availability. Although three local viewing rays suffice to evaluate one SDA without sensing links along every triangle edge, that availability rule would give a different measurement hypergraph. The physical-graph results below use the triangle-clique rule.

\subsection{Projected Directions and Canonical Face Normals}
\begin{figure}[tb]
\centering
\includegraphics[width=.98\columnwidth]{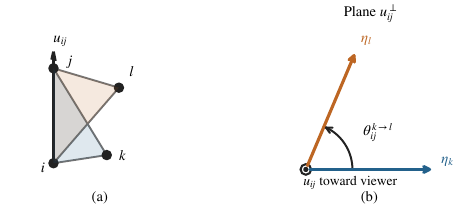}
\caption{Geometry of one SDA. (a) The faces $ijk$ and $ijl$ share the oriented hinge $ij$. (b) Their off-hinge directions are projected onto $u_{ij}^{\perp}$. The SDA is the right-hand rotation from $\eta_k$ to $\eta_l$; the indicated viewing direction fixes the sign convention.}\label{fig:geometry}
\end{figure}

For $\sigma=(i,j;k,l)$, let
\begin{align}
a&=p_j-p_i,& b&=p_k-p_i,& c&=p_l-p_i,\nonumber\\
L&=\norm{a},&u&=a/L,&P_u&=I_3-uu^\top.
\end{align}
Define $\rho_k=\norm{P_ub}$, $\rho_l=\norm{P_uc}$ and
\begin{equation}
\eta_k=P_ub/\rho_k,\qquad \eta_l=P_uc/\rho_l.
\end{equation}
The signed dihedral measurement is
\begin{equation}\label{eq:measurement}
d_\sigma(p)=\begin{bmatrix}c_\sigma\\s_\sigma\end{bmatrix}
=\begin{bmatrix}\eta_k^\top\eta_l\\u^\top(\eta_k\times\eta_l)\end{bmatrix}\in\sphere^1.
\end{equation}
Its angular representative is
\begin{equation}
\theta_{ij}^{k\to l}=\operatorname{wrap}_{2\pi}\atan(s_\sigma,c_\sigma)\in[0,2\pi).
\end{equation}
The positive direction follows the right-hand rule about $u_{ij}$; see Fig.~\ref{fig:geometry}. Circle-valued data are used globally. Continuous local angle coordinates are used only for differentiation.

For a face $F=\{a,b,c\}$ with $a<b<c$, define
\begin{equation}
\nu_F=\frac{(p_b-p_a)\times(p_c-p_a)}{\norm{(p_b-p_a)\times(p_c-p_a)}}.
\end{equation}
For an oriented shared hinge $h$,
\begin{equation}\label{eq:canonical}
\nu_F=\varepsilon_{F,h}(u_h\times\eta_{F\setminus h}),\qquad \varepsilon_{F,h}\in\{\pm1\},
\end{equation}
where the sign depends only on the label ordering. Thus the canonical-normal measurement
\begin{equation}\label{eq:normaldata}
\bar d_{FF'}=\begin{bmatrix}\nu_F^\top\nu_{F'}\\u_h^\top(\nu_F\times\nu_{F'})\end{bmatrix}
=\varepsilon_{F,h}\varepsilon_{F',h}d_\sigma
\end{equation}
differs by a known phase offset of $0$ or $\pi$. Its differential is the same. We use the projected convention for explicit formulas and the canonical convention for face reconstruction, converting by~\eqref{eq:normaldata} when necessary.

\begin{proposition}[Orientation and similarity]\label{prop:invariance}
Modulo $2\pi$,
\begin{equation}
\theta_{ij}^{l\to k}=-\theta_{ij}^{k\to l},\quad
\theta_{ji}^{k\to l}=-\theta_{ij}^{k\to l},\quad
\theta_{ji}^{l\to k}=\theta_{ij}^{k\to l}.
\end{equation}
If $q_i=\lambda Qp_i+t$, with $\lambda>0$ and $Q\in O(3)$, then
\begin{equation}\label{eq:reflection}
c_\sigma(q)=c_\sigma(p),\qquad s_\sigma(q)=\det(Q)s_\sigma(p).
\end{equation}
In particular, every SDA is invariant under $\Sim$.
\end{proposition}
\begin{proof}
Exchanging the off-hinge directions reverses their cross product. Reversing the hinge preserves the projections, since $P_u(p_k-p_j)=P_u(p_k-p_i)$, and reverses the triple product. For a similarity, normalized directions satisfy $u(q)=Qu(p)$ and $\eta_a(q)=Q\eta_a(p)$. The identity $(Qx)\times(Qy)=\det(Q)Q(x\times y)$ gives~\eqref{eq:reflection}. Equation~\eqref{eq:canonical} follows because both sides are unit normals to the same ordered face.
\end{proof}

Consequently, an affinely spanning configuration cannot be globally determined up to $\Sim$ if all selected sine components vanish: its reflection has the same data. A nonzero selected sine excludes an overall reflection, but does not by itself exclude other non-similar realizations.

\subsection{Rigidity Notions}
Let $D_\T(p)=\col(d_\sigma(p))_{\sigma\in\T}$, and let $\Theta_\T$ collect local continuous angular coordinates. The SDA rigidity matrix is
\begin{equation}\label{eq:RD}
\RD(p)=\frac{\partial\Theta_\T(p)}{\partial p}\in\R^{m\times3n},\qquad m=|\T|.
\end{equation}
Since $\mathrm d d_\sigma=(-s_\sigma,c_\sigma)^\top\mathrm d\theta_\sigma$, the differential of the circle-valued map and~\eqref{eq:RD} have the same rank. One SDA supplies one scalar differential constraint.

The similarity tangent space is
\begin{equation}\label{eq:trivial}
\calS(p)=\{\col(v+\omega\times p_i+\alpha p_i)_i:v,\omega\in\R^3,\alpha\in\R\}.
\end{equation}

\begin{definition}[Infinitesimal, local, and global SDA rigidity]
The framework is infinitesimally SDA rigid (ISDAR) if $\ker\RD(p)=\calS(p)$. It is locally SDA rigid if, in some neighborhood of $p$, equality of the selected measurements implies membership in $\Sim\cdot p$. It is globally SDA rigid (GSDAR) if this implication holds for every $q\in\X_G$. A selected set is minimally ISDAR if deleting any one measurement destroys ISDAR.
\end{definition}

In every local or global comparison, the physical graph $G$, selected
index set $\T$, and vertex labels are fixed; the comparison $q\in\X_G$
need not be affinely spanning. Throughout, shape is understood modulo
$\Sim$. In Section~\ref{sec:control}, centroid and scale are fixed by
closed-loop conservation instead.

We seek a minimal set of graph-induced SDAs that determines the labeled shape up to $\Sim$ and has full differential rank. Section~\ref{sec:certificates} constructs sets with both properties.

\section{Basic Properties of SDA Rigidity}\label{sec:local}
We derive the SDA rigidity matrix and establish its rank characterization, generic independence properties, and relationship to bearing rigidity. We then examine the distinction between infinitesimal and global SDA rigidity.

\subsection{The Rigidity Matrix}
For one index $\sigma=(i,j;k,l)$, set
\begin{equation}
h_k=\frac{u\times\eta_k}{\rho_k},\quad h_l=\frac{u\times\eta_l}{\rho_l},\quad
t_k=\frac{a^\top b}{L^2},\quad t_l=\frac{a^\top c}{L^2}.
\end{equation}

\begin{lemma}[SDA rigidity-matrix row]\label{lem:row}
The only possibly nonzero vertex blocks of the rigidity row are
\begin{align}\label{eq:row}
r_i&=(1-t_k)h_k^\top-(1-t_l)h_l^\top,\nonumber\\
r_j&=t_kh_k^\top-t_lh_l^\top,\nonumber\\
r_k&=-h_k^\top,\qquad r_l=h_l^\top.
\end{align}
The formula remains valid when $s_\sigma=0$.
\end{lemma}
\begin{proof}
Write $n_a=u\times\eta_a$. In a smooth moving orthonormal frame of $u^\perp$, the angular velocities of $\eta_k$ and $\eta_l$ contain the same frame-rotation term. Subtracting gives
\begin{equation}\label{eq:phase-diff}
\mathrm d\theta=n_l^\top\mathrm d\eta_l-n_k^\top\mathrm d\eta_k.
\end{equation}
Also, $\mathrm du=L^{-1}P_u\mathrm da$ and $\mathrm dP_u=-\mathrm du\,u^\top-u\,\mathrm du^\top$. Differentiating the normalized projection and using $n_k\perp u,\eta_k$ yields
\begin{equation}
n_k^\top\mathrm d\eta_k=h_k^\top\mathrm db-(u^\top b)h_k^\top\mathrm du.
\end{equation}
Substitution in~\eqref{eq:phase-diff} gives
\begin{equation}
\mathrm d\theta=-h_k^\top\mathrm db+h_l^\top\mathrm dc
+(t_kh_k^\top-t_lh_l^\top)\mathrm da.
\end{equation}
Expanding the three relative-position differentials proves~\eqref{eq:row}. No division by $s_\sigma$ occurs. An equivalent coordinate-free check is $\mathrm d\theta=c_\sigma\mathrm ds_\sigma-s_\sigma\mathrm dc_\sigma$.
\end{proof}

The $t_k,t_l$ terms account for motion of the hinge. Omitting them amounts to differentiating a different problem in which the hinge axis is held fixed. The geometric singularities of~\eqref{eq:row} are zero edge lengths or zero face altitudes, already excluded by $\X_G$.

\subsection{Rank, Local Rigidity, and Generic Independence}
\begin{theorem}[Rank characterization]\label{thm:rank}
For an affinely spanning $p\in\X_G$,
\begin{equation}\label{eq:rank}
(G,p,\T)\text{ is ISDAR}\quad\Longleftrightarrow\quad\rank\RD(p)=3n-7.
\end{equation}
ISDAR implies local SDA rigidity. At a point where the rigidity-matrix rank is locally constant, local SDA rigidity implies ISDAR. A minimally ISDAR set contains exactly $3n-7$ independent rows; deleting any such row also destroys local and global rigidity.
\end{theorem}
\begin{proof}
Similarity invariance gives $\calS(p)\subseteq\ker\RD(p)$. If a motion in~\eqref{eq:trivial} vanishes, then
\begin{equation}
([\omega]_\times+\alpha I)(p_i-p_j)=0\quad\text{for all }i,j.
\end{equation}
Affine spanning implies $[\omega]_\times+\alpha I=0$. Its symmetric and skew-symmetric parts give $\alpha=0$, $\omega=0$, and then $v=0$. Thus $\dim\calS(p)=7$, and rank--nullity proves~\eqref{eq:rank}.

Choose four noncoplanar vertices and remove the seven similarity parameters locally by the gauge
\begin{equation}\label{eq:gauge}
p_1=0,\quad p_2=(1,0,0),\quad p_3=(x_3,y_3,0),\quad y_3>0,
\end{equation}
with $p_4=(x_4,y_4,z_4)$ and the nonzero sign of $z_4$ fixed on the local branch. These coordinate constraints remove the similarity freedoms and define a smooth local cross-section, called a slice, of dimension $d=3n-7$. At full rank, select $d$ independent angular coordinates and apply the inverse function theorem on the slice. Conversely, locally constant rank $r<d$ gives a level manifold of dimension $d-r>0$ by the constant-rank theorem, contradicting local uniqueness.

A full-rank set with more than $d$ rows has a redundant row. A set of $d$ independent rows is minimally ISDAR. After deleting one row, the remaining map on the slice has $d-1$ independent rows. The implicit function theorem supplies a one-dimensional local level set, which contains non-similar configurations. This also proves the last assertion.
\end{proof}

The converse uses local constancy of rank to identify the dimension of the set of configurations with the same measurements.

\begin{proposition}[Generic row matroid]\label{prop:generic}
For fixed $(G,\T)$, the rigidity matrix has a generic rank $r(G,\T)$ attained on a dense open subset of $\X_G$. Its generic row-independent sets define a representable matroid. If $\mathcal I$ is an independent set, then every nonempty $\mathcal J\subseteq\mathcal I$ satisfies
\begin{equation}\label{eq:sparsity}
|\mathcal J|\le3|V(\mathcal J)|-7,
\end{equation}
where $V(\mathcal J)$ denotes its physical-vertex support.
\end{proposition}
\begin{proof}
The quantities in~\eqref{eq:row} satisfy
\begin{equation}
h_k=L\frac{a\times b}{\norm{a\times b}^2},\qquad
h_l=L\frac{a\times c}{\norm{a\times c}^2}.
\end{equation}
Dividing each row by its nonzero hinge length makes every entry rational in the coordinates. After clearing denominators, a minor is either identically zero or nonzero outside a proper algebraic set. Apply this observation to the finitely many row subsets. Row independence is therefore represented over a rational-function field, establishing the matroid statement. For~\eqref{eq:sparsity}, every nonempty row subset has at least four
support vertices; at a generic configuration these vertices affinely
span $\R^3$. Its seven independent similarity motions lie in the
kernel of the support-restricted rows, giving the bound. This
sparsity condition is necessary, not a sufficient independence test.
\end{proof}

\begin{figure}[tb]
\centering
\includegraphics[width=.98\columnwidth]{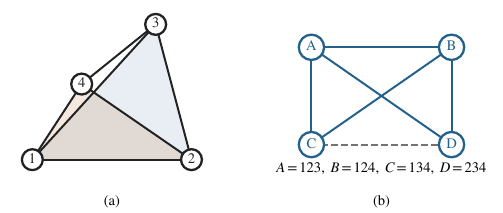}
\caption{From the physical graph to its face index graph. (a) A tetrahedral physical graph has four triangular cliques. (b) These cliques become the four index vertices. Five solid index edges select five tetrahedral SDAs; the dashed edge is the unmeasured sixth face pair. Each index edge encodes one scalar SDA.}\label{fig:index}
\end{figure}

Equation~\eqref{eq:sparsity} gives a necessary sparsity bound on the physical support of an independent row set. Figure~\ref{fig:index} illustrates the physical graph and the associated face-index selection for the initial tetrahedron.

\subsection{Relationship to Bearing Rigidity}\label{sec:bearing}
For a fixed orientation of the physical edges, define
\begin{equation}
B_G(p)=\col\left(b_{ij}\right)_{ij\in E},\qquad b_{ij}=\frac{p_j-p_i}{\norm{p_j-p_i}}.
\end{equation}
The standard bearing rigidity matrix is
\begin{equation}\label{eq:RB}
R_B(p)=\diag\left(\frac{P_{b_{ij}}}{\norm{p_j-p_i}}\right)(H_G\otimes I_3),
\end{equation}
where $H_G$ is an oriented incidence matrix. The trivial bearing motions are translation and scaling, and the maximal rank is $3n-4$~\cite{zhao2016}.

Each SDA is a smooth function of the three relevant unit bearings from a hinge endpoint. In local angle coordinates,
\begin{equation}\label{eq:chain}
\Theta_\T=\Phi\circ B_G,\qquad R_D^\T=J_\Phi R_B.
\end{equation}
The map $J_\Phi$ maps common infinitesimal rotations of the bearing field to zero; the resulting rank loss is characterized below.

\begin{theorem}[Bearing implication and exact rank loss]\label{thm:bearing}
For an affinely spanning admissible SDA framework,
\begin{equation}\label{eq:IBRimp}
\mathrm{ISDAR}\ \Longrightarrow\ \mathrm{IBR}.
\end{equation}
The converse fails in general. If the physical graph contains a nondegenerate triangle, define the three-dimensional subspace
\begin{equation}
\mathcal R_B(p)=\{R_B(p)\col(\omega\times p_i)_i:\omega\in\R^3\}.
\end{equation}
Then
\begin{align}\label{eq:rankloss}
\rank R_D^\T&=\rank R_B-\dim(\ker J_\Phi\cap\im R_B),\nonumber\\
\mathcal R_B&\subseteq\ker J_\Phi\cap\im R_B.
\end{align}
In particular, if
\begin{equation}\label{eq:rotationcomplete}
\ker J_\Phi\cap\im R_B=\mathcal R_B,
\end{equation}
then $\rank R_D^\T=\rank R_B-3$ and ISDAR is equivalent to IBR.
\end{theorem}
\begin{proof}
Equation~\eqref{eq:chain} gives $\ker R_B\subseteq\ker R_D^\T$. If the framework is ISDAR, a vector in $\ker R_B$ must have the form $v_i=t+\omega\times p_i+\alpha p_i$. Its bearing derivative on edge $ij$ is $\omega\times b_{ij}$. The graph must contain a nondegenerate triangle, since otherwise no SDA rows exist. Two nonparallel triangle edges force $\omega=0$. Thus only the four translation--scale motions remain in $\ker R_B$, proving~\eqref{eq:IBRimp}.

The same nonparallel-edge argument shows that the mapping $\omega\mapsto\col(\omega\times b_{ij})$ is injective, so $\dim\mathcal R_B=3$. Common rotations preserve SDAs, proving the inclusion in~\eqref{eq:rankloss}. Applying rank--nullity to the restriction of $J_\Phi$ to $\im R_B$ gives the rank identity. Equation~\eqref{eq:rotationcomplete} yields the stated rank difference and equivalence.
\end{proof}
The condition~\eqref{eq:rotationcomplete} is substantive in the reverse
direction: for an IBR graph it excludes any SDA rank loss beyond the
three common rotational modes. The next example exhibits a larger
rank loss.

\begin{example}[A bearing-rigid graph with only one SDA]\label{ex:bearing}
Let $G=K_4-\{34\}$ and choose four affinely independent points. Its only triangular cliques are $123$ and $124$, so its full SDA set contains just $\theta_{12}^{3\to4}$. Its SDA rank is one, below five.

Nevertheless, the graph is IBR. On a noncollinear triangle, a bearing-preserving velocity satisfies $\dot p_b-\dot p_a=\lambda_{ab}(p_b-p_a)$ on each edge. Triangle closure and two independent edge directions imply that all three $\lambda$ values coincide. Thus a triangle admits only translation and scale. The two triangles share the nonzero edge $12$, forcing their scales to agree; a shared endpoint then forces their translations to agree. Hence $\rank R_B=8$, but $\rank R_D=1$: the rank loss is seven,
strictly larger than the rotational dimension three. This gives a
nondegenerate counterexample to the converse of~\eqref{eq:IBRimp}.
\end{example}

For a complete physical graph, the complete SDA data determine all bearings modulo one common proper rotation, and hence determine the shape up to $\Sim$. The supplementary material gives the exact normalized-Gram test for arbitrary selected sets (Section~\ref{sec:global}) and proves this complete-data equivalence (Section~\ref{sec:complete}). The rank-loss identity in Theorem~\ref{thm:bearing} is an exact algebraic statement; condition~\eqref{eq:rotationcomplete} is not asserted to have a general combinatorial characterization for arbitrary index sets.

\subsection{Local Versus Global SDA Rigidity}
The rank condition in Theorem~\ref{thm:rank} guarantees local
uniqueness up to proper similarity, but does not rule out distinct
realizations with the same SDA data. The following result establishes
that this distinction can persist for a minimal full-rank index set,
and is not confined to a single exceptional configuration.

\begin{theorem}[Infinitesimal rigidity does not imply global rigidity]\label{thm:counter}
There exist a five-vertex physical $3$-tree $G$, an SDA index set
$\T\subseteq\T_D(G)$ with $|\T|=8=3n-7$, and a nonempty open set
$\mathcal U\subseteq\X_G$ such that every $p\in\mathcal U$ is
minimally ISDAR but not GSDAR. More precisely, each such $p$ has at
least four pairwise non-proper-similar realizations with identical
selected SDA data, all having rigidity-matrix rank eight.
\end{theorem}
\begin{proof}
Appendix~\ref{app:counter} gives four pairwise non-proper-similar
five-vertex realizations with identical values of eight selected
SDAs. The five root measurements are independent and each
new-vertex Jacobian is nonsingular; hence all four rigidity
matrices have rank eight. After fixing a local similarity gauge,
the selected measurement map has an invertible derivative on an
eight-dimensional slice at each realization. By the inverse
function theorem, each realization has a local inverse branch.
The images of these branches contain a common open neighborhood
of the shared measurement vector. Its preimage on one local slice
is open. Allowing the similarity parameters to vary in a local
slice chart gives a nonempty open set $\mathcal U\subseteq\X_G$,
each of whose configurations has four distinct regular equal-data
realizations. Eight independent constraints give minimal ISDAR,
whereas the additional non-similar realizations rule out GSDAR.
\end{proof}

Theorem~\ref{thm:counter} is an existence result, not a claim
that every minimal SDA index set admits multiple realizations.
The number of realizations depends on the selected indices and
configuration. Even for a physical $3$-tree, maximal differential
rank alone cannot certify global uniqueness. This motivates the
index constructions in Section~\ref{sec:certificates}, which
guarantee both infinitesimal and global rigidity.

\section{Minimal SDA Index Sets and Laman Constructions}\label{sec:certificates}
We construct minimal SDA index sets by adding one vertex at a time and proving uniqueness at each step. Same-hinge identities then supply derived edges, and Henneberg operations establish Laman sparsity of the augmented index graph. Throughout this section, nondegeneracy means that every tetrahedron in the supplied construction has nonzero volume.

\subsection{Geometric Basis of the Construction}\label{sec:reconstruction}
A tetrahedron has five shape degrees of freedom modulo proper
similarities. The following minimal selected-measurement result builds
on tetrahedral dihedral reconstruction~\cite{paille2015} and additionally
identifies the differential rank needed for SDA rigidity.

\begin{theorem}[Five-SDA tetrahedral determination]\label{thm:seed}
Any five of the six canonical face-pair SDAs of a nondegenerate
labeled tetrahedron determine it up to $\Sim$. Their rigidity matrix
has rank five. Projected SDA representatives give the same conclusion
after the known label-dependent conversion~\eqref{eq:normaldata}.
\end{theorem}
\begin{proof}
The proof is given in Appendix~\ref{app:seed}. Five cosines determine the outward-normal Gram matrix through its positive null vector; the signs exclude reflection. Smooth reconstruction on a similarity slice establishes rank five.
\end{proof}

After reconstructing the initial tetrahedron, we attach vertices using SDAs about known hinge axes.
Let $A=abc$ be a known noncollinear anchor face. A new vertex $x$ creates faces $E=abx$, $F=acx$, and $H=bcx$. The three selected measurements compare each side face with the anchor face:
\begin{equation}\label{eq:anchorindices}
\bar d_{AE},\qquad\bar d_{AF},\qquad\bar d_{AH}.
\end{equation}

\begin{theorem}[Triangular extension]\label{thm:extension}
If $p_a,p_b,p_c,p_x$ are noncoplanar, then the anchor coordinates and~\eqref{eq:anchorindices} uniquely determine $p_x$. The Jacobian of these three angular coordinates with respect to $p_x$ is nonsingular.
\end{theorem}
\begin{proof}
Each hinge axis is known from the anchors. For its consistently oriented canonical measurement $(c_r,s_r)$, Rodrigues' formula gives the corresponding side normal as
\begin{equation}\label{eq:Rodrigues}
\nu_r=c_r\nu_A+s_r(u_r\times\nu_A),\qquad r\in\{E,F,H\}.
\end{equation}
If the index orientation is reversed, use the equivalent reversed signed coordinate first. Let $a_r$ be a known point on hinge $r$. The three side planes give
\begin{equation}\label{eq:planeintersection}
N_xp_x=b_x,\qquad
N_x=\begin{bmatrix}\nu_E^\top\\\nu_F^\top\\\nu_H^\top\end{bmatrix},\quad
b_x=\begin{bmatrix}\nu_E^\top a_E\\\nu_F^\top a_F\\\nu_H^\top a_H\end{bmatrix}.
\end{equation}
The rows are independent by Lemma~\ref{lem:normals}, so the intersection
is unique. Any admissible equal-data candidate has the same side-face
normals by~\eqref{eq:Rodrigues} and hence lies in these three planes,
regardless of its initially unspecified side of the anchor face.

For the differential statement, write $\alpha=(\theta_{AE},\theta_{AF},\theta_{AH})$ and differentiate $\nu_r(\alpha_r)^\top(p_x-a_r)=0$. This yields
\begin{equation}
N_x\,\mathrm dp_x+\Lambda_x\,\mathrm d\alpha=0,
\end{equation}
where $\Lambda_x$ is diagonal with
\begin{equation}
(\Lambda_x)_{rr}=\left(\frac{\partial\nu_r}{\partial\alpha_r}\right)^\top(p_x-a_r).
\end{equation}
Equation~\eqref{eq:Rodrigues} implies $\partial\nu_r/\partial\alpha_r=u_r\times\nu_r$, up to the selected orientation sign. This is an in-plane unit vector normal to the hinge. Therefore
\begin{equation}
|(\Lambda_x)_{rr}|=\dist(p_x,\aff(h_r))>0.
\end{equation}
Both factors in
\begin{equation}\label{eq:Jextension}
J_x=\frac{\partial\alpha}{\partial p_x}=-\Lambda_x^{-1}N_x
\end{equation}
are nonsingular, completing the proof.
\end{proof}

The anchor-face selection~\eqref{eq:anchorindices} determines the new vertex by intersecting three side planes about known axes. The multiple-realization construction in Theorem~\ref{thm:counter} illustrates why global uniqueness depends on the selected indices.

\begin{figure}[tb]
\centering
\includegraphics[width=.98\columnwidth]{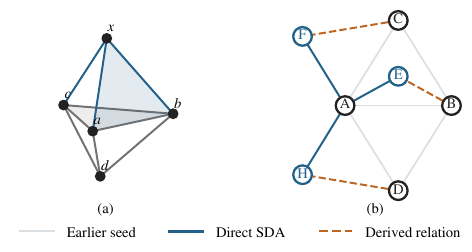}
\caption{Triangular extension and its auxiliary index representation. (a) A new physical vertex $x$ is attached to the known face $A=abc$ of the earlier tetrahedron $abcd$. (b) Solid blue edges $AE,AF,AH$ are direct measurements; dashed orange edges $BE,CF,DH$ are derived relations obtained using the already reconstructed support tetrahedron. Light gray edges belong to the index graph of the earlier tetrahedron. Here $B=abd$, $C=acd$, $D=bcd$, $E=abx$, $F=acx$, and $H=bcx$.}\label{fig:attachment}
\end{figure}

\subsection{Minimal SDA Index Sets on a Spanning 3-Tree}
\begin{definition}[SDA index set on a 3-tree]
A physical 3-tree is generated from $K_4$ by repeatedly adding a vertex adjacent to all three vertices of an existing triangular clique. Fix a construction order. Select any five SDA indices on the root tetrahedron and the three anchor-face indices~\eqref{eq:anchorindices} for each subsequent vertex. Denote this direct set by $\T_{\rm dir}$.
\end{definition}

The root has six physical edges, four faces, and five direct measurements. Each addition contributes three physical edges, three faces, and three direct measurements. Consequently,
\begin{equation}\label{eq:counts}
|E|=3n-6,\quad |\F(G)|=3n-8,\quad |\T_{\rm dir}|=3n-7.
\end{equation}

\begin{theorem}[Minimal SDA rigidity on a 3-tree]\label{thm:3tree}
If every construction tetrahedron is nondegenerate, then
\begin{equation}
\rank R_D^{\T_{\rm dir}}(p)=|\T_{\rm dir}|=3n-7,
\end{equation}
and $(G,p,\T_{\rm dir})$ is GSDAR. Deleting any direct measurement destroys local and global rigidity.
\end{theorem}
\begin{proof}
Theorem~\ref{thm:seed} gives five independent rows for the initial tetrahedron. When adding $x$, put its three coordinates last. The new rigidity matrix has the block form
\begin{equation}\label{eq:rankblock}
R_{r+1}=\begin{bmatrix}R_r&0\\ *&J_x\end{bmatrix}.
\end{equation}
Any vanishing row combination has zero coefficients on the three new rows by the last three columns and Theorem~\ref{thm:extension}. Independence of the old rows then gives zero for all remaining coefficients. Each step increases rank by three, establishing the count.

For global rigidity, take any $q\in\X_G$ with the same selected SDA
data. By Theorem~\ref{thm:seed}, a proper similarity aligns its root
tetrahedron with that of $p$. Assume all earlier vertices coincide.
The next anchor triangle and the three anchor SDAs then agree.
Since the target attachment is noncoplanar, an anchor--side SDA
has nonzero sine. Equality of this signed measurement forces the
candidate attachment to be noncoplanar as well: coplanarity would
make its two face normals parallel or antiparallel and its sine zero.
Thus Theorem~\ref{thm:extension} applies to $q$ and recovers the same
unique new vertex. Induction aligns the full configuration. Deletion
of a direct row destroys local and hence global rigidity by
Theorem~\ref{thm:rank}.
\end{proof}

\begin{corollary}[Physical-graph sufficient condition]\label{cor:spanning}
If $G$ contains a spanning 3-tree, it admits $3n-7$ graph-induced SDAs that are simultaneously minimally ISDAR and GSDAR at generic configurations.
\end{corollary}
\begin{proof}
Apply the construction on that spanning subgraph. Its finitely many tetrahedral volumes are nonzero generically. Additional physical edges or additional measurements cannot destroy the established uniqueness.
\end{proof}

For a prescribed $\T$ containing the constructed direct set, the same rigidity conclusion follows from the selected subset. Table~\ref{tab:algorithm} gives reconstruction from a supplied spanning 3-tree order.

\subsection{Exact Fixed-Hinge Combinatorics}
Fix a physical hinge $h$ and let $\F_h=\{F\in\F(G):h\subset F\}$, with $s_h=|\F_h|$. Retain only selected index edges whose hinge is $h$, obtaining the graph $\Gamma_h$. Isolated face vertices are retained. Orient each index edge consistently with its selected signed coordinate and let $B_h$ be the resulting incidence matrix of $\Gamma_h$. With an independently chosen incidence orientation, the factorization below instead reads $R_h=S_hB_hJ_h$, where $S_h$ is the corresponding diagonal sign matrix.

\begin{theorem}[Fixed-hinge graphic matroid]\label{thm:hinge}
For every $p\in\X_G$, there is a full-row-rank matrix $J_h(p)$ such that
\begin{equation}\label{eq:hinge-rank}
R_h(p)=B_hJ_h(p),\qquad\rank R_h=s_h-c(\Gamma_h).
\end{equation}
A same-hinge row set is independent if and only if its index edges form a forest. Using only the selected data at that hinge, all pairwise SDAs are recoverable if and only if $\Gamma_h$ is connected. The cardinality-minimal recovery sets are exactly the spanning trees.
\end{theorem}
\begin{proof}
Choose a local orthonormal frame $(r_h,t_h,u_h)$ depending only on the hinge endpoints. Write each canonical face normal as $\nu_F=r_h\cos\phi_F+t_h\sin\phi_F$. Locally, the selected angles satisfy $\Theta_h=B_h\phi_h+\kappa_h$, with constant convention offsets $\kappa_h$. Differentiating gives the factorization with $J_h=\partial\phi_h/\partial p$.

For each $F=h\cup\{k\}$, fix the hinge endpoints and move only $p_k$ tangentially around the hinge. Its phase changes with nonzero derivative, while every other same-hinge phase is unchanged. Thus $J_h$ has full row rank and a right inverse. Consequently $\rank(B_hJ_h)=\rank B_h=s_h-c(\Gamma_h)$, and the forest criterion follows from the incidence-matrix row matroid.

If $\Gamma_h$ is connected, path sums recover every phase difference modulo $2\pi$. If it is disconnected, rotate the off-hinge vertices of one component by a common sufficiently small angle about $h$. All within-component measurements are preserved, whereas a phase difference to another component changes. Openness of $\X_G$ preserves admissibility. The minimal connected edge sets are spanning trees.
\end{proof}

\begin{figure}[tb]
\centering
\includegraphics[width=.98\columnwidth]{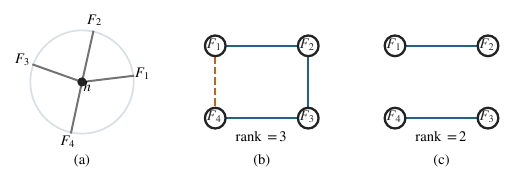}
\caption{Exact same-hinge dependencies. (a) The incident face normals have angular phases in a common normal plane. (b) A tree determines all phase differences; its additional dashed edge is derived by a path sum. (c) Two components retain two independent phase offsets and provide only two independent SDA rows.}\label{fig:hinge}
\end{figure}

Figure~\ref{fig:hinge} shows cycle dependence and the component phase freedom left by the fixed-hinge data. Measurements at other hinges may couple these component phases.

Across different hinges, recovery also depends on the hinge directions within the incident face planes. The reconstruction in Theorems~\ref{thm:seed} and~\ref{thm:extension} provides the hinge directions and face geometry required by the labeled construction.

\subsection{Henneberg-I Augmentation by Derived SDAs}
To express the reconstruction as an index-graph condition, we retain physical face and hinge labels and distinguish direct from derived edges. A derived edge represents a graph-induced SDA determined by the direct data, with a smooth local expression near each nondegenerate realization. Such relations follow either from same-hinge composition or from geometric reconstruction, and add no independent measurements.

Write the canonical circle-valued measurement as
\begin{equation}\label{eq:complexSDA}
z^h_{UV}=\nu_U^\top\nu_V+\mathrm i\,u_h^\top(\nu_U\times\nu_V).
\end{equation}
All measurements in a composition use the same oriented hinge. Reverse face order means complex conjugation.
\begin{lemma}[Same-hinge composition]\label{lem:compose}
If $U,V,W$ contain the same hinge $h$, then
\begin{equation}\label{eq:compose}
z^h_{UW}=z^h_{UV}z^h_{VW}.
\end{equation}
This identity holds with a moving hinge as well as a fixed one.
\end{lemma}
\begin{proof}
Choose an oriented orthonormal basis of $u_h^\perp$ and express each face normal by its phase $\phi_K$. Then $z^h_{UV}=\exp(\mathrm i(\phi_V-\phi_U))$, and the intermediate phase cancels. The identity holds at every admissible configuration, so differentiating it includes hinge motion automatically.
\end{proof}

For an attachment to $A=abc$, choose an earlier supporting tetrahedron $abcd$ and write $B=abd$, $C=acd$, $D=bcd$, $E=abx$, $F=acx$, and $H=bcx$. Such a support exists for every face of a physical 3-tree. The recovered old framework determines $AB,AC,AD$, whether or not they were directly selected. Equation~\eqref{eq:compose} gives
\begin{equation}\label{eq:three-derived}
z_{BE}=\overline z_{AB}z_{AE},\quad
z_{CF}=\overline z_{AC}z_{AF},\quad
z_{DH}=\overline z_{AD}z_{AH}.
\end{equation}
The three hinges are respectively $ab,ac,bc$. These circle-valued formulas avoid branch-cut ambiguities.

Let $\beta=(\alpha_{AB},\alpha_{AC},\alpha_{AD})^\top=f(\Theta_{\rm old})$ and $\alpha=(\alpha_{AE},\allowbreak\alpha_{AF},\allowbreak\alpha_{AH})^\top$. The reconstruction in Theorems~\ref{thm:seed} and~\ref{thm:extension} makes $f$ locally smooth. Consistent continuous representatives of the derived angles satisfy $\gamma=\alpha-f(\Theta_{\rm old})+2\pi k$ with constant integer $k$, so
\begin{equation}\label{eq:derivedrows}
R_{\rm drv}=R_{\rm new}-Df\,[R_{\rm old}\ \ 0].
\end{equation}
Iterating this relation shows that augmentation leaves the measurement rank unchanged:
\begin{equation}\label{eq:augrank}
\rank\begin{bmatrix}R_{\rm dir}\\R_{\rm drv}\end{bmatrix}
=\rank R_{\rm dir}.
\end{equation}

\begin{proposition}[Henneberg-I augmented index graph]\label{prop:laman}
Start with the root index graph $K_4-e$. For each triangular attachment add $E$ adjacent to $A,B$, $F$ adjacent to $A,C$, and $H$ adjacent to $A,D$. Mark $AE,AF,AH$ direct and $BE,CF,DH$ derived. The resulting graph $\mathcal I^+$ is Laman, with
\begin{align}\label{eq:augcounts}
f:=|V(\mathcal I^+)|&=3n-8,\nonumber\\
|E_{\rm dir}|&=3n-7,\quad |E_{\rm drv}|=3(n-4),\nonumber\\
|E(\mathcal I^+)|&=6n-19=2f-3.
\end{align}
\end{proposition}
\begin{proof}
A Laman graph has $2f-3$ edges and at most $2|S|-3$ induced edges for every node subset $S$ with $|S|\ge2$. The root $K_4-e$ satisfies these conditions. Each new face is introduced by a Henneberg-I operation, joining a new node to two distinct old nodes. If $S$ contains the new node and at least two old nodes, the old sparsity bound plus at most two edges gives $2(|S|-1)-3+2=2|S|-3$. A two-node subset contains at most one edge. Subsets without the new node inherit the old bound. The total tight count increases by two per new node. Three such operations prove the induction and~\eqref{eq:augcounts}.
\end{proof}

Figure~\ref{fig:attachment} distinguishes the direct and derived edges. Proposition~\ref{prop:laman} establishes their graph sparsity, while~\eqref{eq:derivedrows} and~\eqref{eq:rankblock} establish the increase in the rank of the SDA rigidity matrix. These conclusions use the labeled reconstruction of $\mathcal I^+$.

\subsection{Compatibility of Face Normals}
The augmented index graph has direct measurement edges and derived
relation edges. Its Laman count is combinatorial; separately, the
normals of a realizable three-dimensional framework satisfy geometric
compatibility equations. The latter explain why $f$ unit normals,
with $2f$ degrees of freedom, represent only $3n-4$ physical
coordinates modulo translation and scale. Denote their local
compatible manifold by $\mathcal N$.
\begin{proposition}[Local normal compatibility]\label{prop:compatibility}
Near a realization with nondegenerate construction tetrahedra, the compatible canonical face normals form a smooth manifold of dimension $3n-4$. Modulo common proper rotation its dimension is $3n-7$.
\end{proposition}
\begin{proof}
At each attachment impose
\begin{align}\label{eq:compatibility}
(\nu_A\times\nu_B)^\top\nu_E&=0,\nonumber\\
(\nu_A\times\nu_C)^\top\nu_F&=0,\nonumber\\
(\nu_A\times\nu_D)^\top\nu_H&=0.
\end{align}
Each relation states that three normals are perpendicular to a common physical hinge. For example, $w=\nu_A\times\nu_B\ne0$ because the support tetrahedron is nondegenerate. At a compatible point, $w\perp\nu_E$, so $w$ is a nonzero tangent vector to $\sphere^2$ at $\nu_E$ and the derivative of $w^\top\nu_E$ in that tangent plane is nonzero. The three equations act on distinct new normals. Ordering attachments gives a block triangular constraint Jacobian with three independent new rows at every step. The $3(n-4)$ equations therefore define a local manifold of dimension $2f-3(n-4)=3n-4$.

Conversely, the equations are locally sufficient for realization.
The root canonical normals can be converted to outward normals by
fixed signs on a neighborhood. Their $4\times3$ matrix retains rank
three and a strictly positive null vector. Choosing all four plane
offsets equal to one yields a bounded intersection with nonempty
interior: the positive null vector excludes recession directions,
and each triple of planes intersects on the interior side of the
fourth plane. The three-normal minors are nonzero, so these vertices
vary smoothly with the normals. Lemma~\ref{lem:support} gives
uniqueness modulo translation and positive scaling.

For each attachment, $\nu_A\times\nu_B$ is along the already recovered
hinge $ab$. The first equation in~\eqref{eq:compatibility} makes
$\nu_E$ perpendicular to this hinge, and similarly for $F,H$.
The three prescribed side planes therefore pass through their known
hinges; their normal matrix remains nonsingular near the target.
Solving~\eqref{eq:planeintersection} reconstructs $p_x$ smoothly.
The induced face normals match the prescribed ones, since their signs
are fixed by continuity. These constructions give a smooth local
inverse to the position-to-normal map modulo translation and scaling.
Because the root normals span $\R^3$, the common $SO(3)$ action is
free, giving the stated quotient dimension.
\end{proof}

Since $f=3n-8$ by~\eqref{eq:counts}, two distinct counts agree:
\begin{align}\label{eq:dimensionbridge}
\dim(\mathcal N/SO(3))
&=2f-3(n-4)-3=3n-7,\nonumber\\
|E(\mathcal I^+)|
&=\underbrace{(3n-7)}_{\text{direct}}
+\underbrace{3(n-4)}_{\text{derived}}=2f-3.
\end{align}
The first is the geometric dimension of the compatible normal
manifold modulo rotation; the second counts edges of the augmented
Laman graph. Derived edges encode SDAs determined by the direct data,
whereas~\eqref{eq:compatibility} constrains realizable face normals;
there is no one-to-one identification between these two kinds of
relations. The local reconstruction shows that the $3n-7$ direct
SDAs form coordinates on the compatible shape manifold.

\subsection{Information-Preserving Henneberg-II Substitution}
An old direct measurement can be replaced by two measurements through a new face whose signed difference recovers the original measurement. The resulting index-edge split preserves rank and global uniqueness while allowing another selection on the same physical graph. We use the following Henneberg-II graph property~\cite{haas2005}.
\begin{lemma}[Henneberg-II sparsity preservation]\label{lem:HII}
In a Laman graph, delete an edge $UV$, add a new node $X$, and join $X$ to $U,V,W$, where $W$ is a third distinct old node. The resulting graph is Laman.
\end{lemma}
\begin{proof}
The total count changes by $-1+3=2$ edges and one node. For a subset containing $X$, let $S$ be its old nodes and $t=|S\cap\{U,V,W\}|$. If $|S|=1$, at most one edge is present. If $|S|\ge2$ and $t\le2$, the edge count is at most $2|S|-3+2$. If $t=3$, the deleted edge $UV$ belongs to $S$, so the bound is $2|S|-3-1+3$. Both equal $2(|S|+1)-3$. Other subsets inherit sparsity.
\end{proof}

Assume the old direct set contains $AB$ on hinge $ab$. Add the physical vertex $x$ to the anchor triangle $abc$ as before, but select
\begin{equation}\label{eq:HIIset}
\T_{\rm II}=(\T_{\rm old}\setminus\{AB\})
\cup\{AE,BE,AF,AH\}.
\end{equation}
The physical hinge $ab$ is retained; only its selected face-pair measurement $AB$ is removed. The ordinary extension would use $\T_{\rm I}=\T_{\rm old}\cup\{AE,AF,AH\}$.

\begin{theorem}[SDA-preserving index-edge splitting]\label{thm:HII}
Let $A=abc$, $B=abd$, $C=acd$, and $D=bcd$ belong to an earlier nondegenerate supporting tetrahedron. Assume $AB$ is currently direct, and orient $AB,AE,BE$ consistently about $ab$. Attach $x$ to $abc$ with $abcx$ nondegenerate and use $E=abx$, $F=acx$, $H=bcx$. If the old direct set is minimally ISDAR, then so is~\eqref{eq:HIIset}. If the old framework is GSDAR, the extension is also GSDAR. Two configurations in the common admissible domain have identical $\T_{\rm I}$ measurements if and only if they have identical $\T_{\rm II}$ measurements.
\end{theorem}
\begin{proof}
Since $A,B,E$ contain the same oriented hinge, \hfil\break Lemma~\ref{lem:compose} gives
\begin{equation}\label{eq:HIIrecover}
z_{AB}=z_{AE}\overline z_{BE},\qquad
z_{BE}=\overline z_{AB}z_{AE}.
\end{equation}
Thus either measurement set determines the other by circle-valued products, proving that they specify the same sets of configurations for any consistent measurements. For the derivatives,
\begin{equation}\label{eq:HIIrows}
\begin{bmatrix}r_{AE}\\r_{BE}\end{bmatrix}
=\begin{bmatrix}0&1\\-1&1\end{bmatrix}
\begin{bmatrix}r_{AB}\\r_{AE}\end{bmatrix}.
\end{equation}
The $2\times2$ matrix has determinant one. Here $r_{AB}$ is padded
with three zero columns for the new vertex, whereas $r_{AE}$ and
$r_{BE}$ act on the extended framework. Thus~\eqref{eq:HIIrows}
is an invertible row change in the same extended configuration space;
all other rows agree. The ordinary extension increases rank by three through~\eqref{eq:rankblock}. Hence
\begin{equation}
\rank R_{\rm II}=\rank R_{\rm I}=3(n+1)-7.
\end{equation}
Also $|\T_{\rm II}|=(3n-7)-1+4=3(n+1)-7$, proving minimality.

For global uniqueness, an equal-data candidate recovers the deleted old SDA by~\eqref{eq:HIIrecover}. Global SDA rigidity of the old framework aligns all its vertices by one proper similarity. The retained anchor measurements $AE,AF,AH$ then recover the unique new vertex by Theorem~\ref{thm:extension}. This argument applies to every candidate in the admissible domain.
\end{proof}

To obtain the Laman representation, replace the old augmented edge set by
\begin{equation}\label{eq:HIIaug}
E^+_{\rm II}=(E^+_{\rm old}\setminus\{AB\})
\cup\{AE,BE,AF,AH,CF,EF,DH\}.
\end{equation}
The four edges in~\eqref{eq:HIIset} are direct, while $CF,EF,DH$ are derived. The following order realizes~\eqref{eq:HIIaug}: first add $F$ joined to $A,C$ (Henneberg-I); then split $AB$ by adding $E$ joined to $A,B,F$ (Henneberg-II); finally add $H$ joined to $A,D$ (Henneberg-I). Every adjacency is a valid shared-hinge relation, including $E\cap F=ax$. Proposition~\ref{prop:laman} and Lemma~\ref{lem:HII} prove Laman sparsity, with three new nodes and six net new edges.

To derive $EF$, recover $AB$, reconstruct the old block, and determine $x$ from the three anchor measurements. Then evaluate
\begin{equation}\label{eq:EFderived}
z_{EF}=\nu_E^\top\nu_F+
\mathrm i\,u_{ax}^\top(\nu_E\times\nu_F).
\end{equation}
The smooth local inverses in Theorems~\ref{thm:seed} and
\ref{thm:extension} make this a unique similarity-invariant and
locally smooth function of the direct data. The edges $CF,DH$ follow from same-hinge composition, whereas $EF$ follows from the reconstructed geometry. Recovering the deleted direct measurement also recovers every earlier derived edge. Measurement evaluation follows the physical reconstruction order.

\begin{figure}[tb]
\centering
\includegraphics[width=.98\columnwidth]{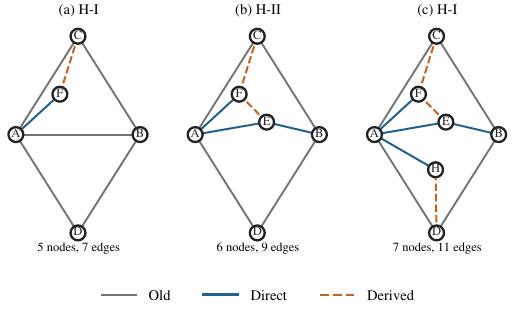}
\caption{A physically labeled Henneberg-II augmentation. (a) Add face node $F$ with edges $AF,CF$. (b) Delete index edge $AB$ and add $E$ with edges $AE,BE,EF$. The physical hinge $ab$ remains. (c) Add $H$ with edges $AH,DH$. Gray edges belong to the retained root; blue solid edges are new direct SDAs and orange dashed edges are derived. Node labels denote $A=abc$, $B=abd$, $C=acd$, $D=bcd$, $E=abx$, $F=acx$, $H=bcx$.}\label{fig:HII}
\end{figure}

\subsection{The Resulting Graph Condition}
The following construction combines the two operations. Physical labels specify the faces and hinges; the direct/derived assignment specifies which SDAs must be measured.

\begin{definition}[Labeled Laman construction]\label{def:labeled}
A labeled Laman construction consists of a physical 3-tree order, a five-edge index graph for the initial tetrahedron, an earlier supporting tetrahedron for each anchor face, and a direct/derived edge assignment. Each attachment uses either Proposition~\ref{prop:laman} or~\eqref{eq:HIIset}--\eqref{eq:HIIaug}; the latter requires the split edge $AB$ to be currently direct. Face triples and physical hinges are retained as labels. Only the prescribed augmentation edges are included, not the full closure of all derivable SDAs.
\end{definition}
\begin{theorem}[Constructive sufficient graph condition]\label{thm:labeled}
A labeled Laman construction on $n$ physical vertices yields a Laman augmented index graph with $3n-8$ nodes, $3n-7$ direct edges, and $3(n-4)$ derived edges. At every realization with nondegenerate construction tetrahedra, its direct set is minimally ISDAR and GSDAR. Deleting any direct measurement destroys local and global rigidity. Consequently such a construction is a sufficient generic graph condition, checkable from its supplied labeled construction order.
\end{theorem}
\begin{proof}
The initial tetrahedron is minimally ISDAR and GSDAR by Theorem~\ref{thm:seed}. An ordinary attachment preserves these properties by Theorem~\ref{thm:extension} and~\eqref{eq:rankblock}; a splitting attachment does so by Theorem~\ref{thm:HII}. Both add three net direct measurements, three derived edges, and three face nodes, and both preserve the Laman conditions. Induction proves the claims. Smooth local reconstruction also propagates, validating every derived
edge. Independence of all $3n-7$ \emph{direct} rows follows from the
reconstruction and substitution arguments, not from Laman sparsity
alone. Deleting one direct row leaves a one-dimensional local level
set by Theorem~\ref{thm:rank}; derived relations are not independent
observations that could replace the deleted measurement. Nonzero construction volumes hold generically, giving the last assertion.
\end{proof}

\begin{remark}[Scope of the labeled Laman certificate]\label{rem:laman-scope}
Laman sparsity of a face index graph alone does not imply SDA rigidity.
For instance, let $G$ consist of the hinge $12$ and edges
$1k,2k$ for $k=3,4,5,6$. Its four triangular cliques
$12k$ admit a $K_4-e$ face index graph, which is Laman,
but all selected SDAs share hinge $12$. Theorem~\ref{thm:hinge}
then bounds the SDA rank by three, rather than $3n-7=11$.
Theorem~\ref{thm:labeled} instead certifies rigidity through the
\emph{combination} of a physical construction order, face/hinge
labels, direct measurements, and derived relations. The
augmented graph is a combinatorial representation of these
relations, not an additional set of independent constraints.
\end{remark}

The construction is verified by checking the supplied physical 3-tree order, face and hinge labels, and supporting tetrahedra. The Henneberg-II operation changes the measurement selection on that physical order. Table~\ref{tab:algorithm} gives the selection and reconstruction procedures. A spanning 3-tree is sufficient, but not necessary. The one-SDA
common-edge gluing theorem (Appendix~\ref{app:gluing},
Theorem~\ref{thm:gluing}) combines two globally SDA-rigid
blocks sharing a single physical edge: their internal
measurements determine the blocks up to a relative hinge
rotation, and one bridge SDA resolves that remaining freedom.
Figure~\ref{fig:gluing} gives a minimally rigid six-vertex
example with no spanning 3-tree. Finding broader construction
orders and general necessary-and-sufficient graph conditions
remains open.

\begin{table}[t]
\caption{SDA selection and reconstruction from a given construction order}\label{tab:algorithm}
\centering\small
\begin{tabular}{@{}p{.15\columnwidth}p{.79\columnwidth}@{}}
\toprule
Phase&Input, operations, and output\\\midrule
Select&Input: a physical 3-tree order, supporting tetrahedra, and Type-I/II choices. Choose five root indices. At each attachment apply the prescribed direct/derived augmentation; record each Type-II replacement. Output: the selected indices, augmented graph, and substitution record.\\
Recover&Input: the construction order, edge assignments, substitution record, and consistent direct circle data. Undo Type-II replacements in reverse order by~\eqref{eq:HIIrecover}. Complete the root normal Gram matrix and reconstruct a root representative in a fixed similarity gauge. In physical order, rotate the side normals by~\eqref{eq:Rodrigues} and solve~\eqref{eq:planeintersection}. Output: the uniquely determined labeled configuration up to $\Sim$.\\
\bottomrule
\end{tabular}
\end{table}

\section{Formation Stabilization}\label{sec:control}
We use the selected SDAs as formation constraints. Infinitesimal rigidity gives positive curvature of the potential transverse to the desired similarity orbit, leading to local exponential shape stabilization.

\subsection{Formation Objective and Controller}
Consider single-integrator agents $\dot p_i=u_i$. Let $p^\star$ be an ISDAR target in $\X_G$, and prescribe $d_\sigma^\star=d_\sigma(p^\star)$ for $\sigma\in\T$. Define
\begin{align}
\sin e_\sigma&=s_\sigma c_\sigma^\star-c_\sigma s_\sigma^\star,\nonumber\\
\cos e_\sigma&=c_\sigma c_\sigma^\star+s_\sigma s_\sigma^\star.
\end{align}
For positive weights $w_\sigma$, use the smooth potential
\begin{equation}\label{eq:potential}
V(p)=\sum_{\sigma\in\T}w_\sigma(1-d_\sigma(p)^\top d_\sigma^\star)
=\sum_{\sigma\in\T}w_\sigma(1-\cos e_\sigma).
\end{equation}
With $W=\diag(w_\sigma)$, its exact gradient gives
\begin{equation}\label{eq:controller}
\dot p=-\nabla V(p)=-R_D^\T(p)^\top W\sin e.
\end{equation}
Each SDA involves the four agents
$V(\sigma)=\{i,j,k,l\}$. The \emph{constraint hypergraph}
$\mathcal H=(V,\{V(\sigma):\sigma\in\T\})$ describes this
information dependence. For every $\sigma$, assign one evaluator
(an involved agent or a processor) satisfying the following
implementation assumptions: (i) it obtains the four agents'
relative-position vectors in a common oriented Euclidean frame,
including the metric lengths needed in~\eqref{eq:row};
(ii) it computes $d_\sigma$ and the four gradient contributions;
(iii) communication delivers these contributions to the involved
agents, with known frame transformations to their actuator axes.
Paths used for this exchange need not coincide with the physical
edges defining triangle-clique availability. Under this
constraint-local computation model,
\begin{equation}
u_i=-\sum_{\sigma:\,i\in V(\sigma)}w_\sigma\sin e_\sigma\nabla_{p_i}\theta_\sigma.
\end{equation}
SDA evaluation alone requires only calibrated relative bearings;
the exact feedback above additionally requires metric relative
positions and the stated communication/orientation information.
Instantaneous exact evaluation is assumed in the stability analysis;
the result is not an SDA-only or bearing-only implementation.
Using circle-valued errors in~\eqref{eq:potential} avoids angular
unwrapping.

\subsection{Centroid and Scale Invariance}
Let $H_c=I_n-\one\one^\top/n$ and define
\begin{equation}
\bar p=\frac1n\sum_i p_i,\qquad p_c=(H_c\otimes I_3)p,\qquad\rho(p)=\norm{p_c}.
\end{equation}
Conservation properties of invariant gradient coordination laws have been studied more generally in~\cite{sun2018}. The following proposition establishes conservation of the centroid and scale.

\begin{proposition}[Conserved centroid and scale]\label{prop:conservation}
Along every solution in $\X_G$ of~\eqref{eq:controller}, $\bar p$ and $\rho(p)$ are constant.
\end{proposition}
\begin{proof}
Translation invariance gives $(\one^\top\otimes I_3)\nabla V=0$, hence $\dot{\bar p}=0$. Scale invariance gives $p^\top\nabla V=0$. Combining them yields $p_c^\top\nabla V=0$, and therefore $\frac{d}{dt}\norm{p_c}^2=-2p_c^\top\nabla V=0$.
\end{proof}

For fixed $\bar p_0$ and $\rho_0>0$, define the invariant manifold
\begin{equation}
\Sigma_{\bar p_0,\rho_0}=\{p\in\X_G:\bar p=\bar p_0,\ \rho(p)=\rho_0\}.
\end{equation}
The target orbit on this manifold is
\begin{equation}\label{eq:orbit}
\mathcal O^\star=\left\{\one\otimes\bar p_0+
\frac{\rho_0}{\rho^\star}(I_n\otimes Q)p_c^\star:Q\in\SO\right\},
\end{equation}
where $\rho^\star=\norm{p_c^\star}$.

\begin{theorem}[Local exponential stability of the target orbit]\label{thm:control}
If $p^\star$ is ISDAR, then $\mathcal O^\star$ is a locally exponentially stable equilibrium manifold of~\eqref{eq:controller} relative to $\Sigma_{\bar p_0,\rho_0}$. A sufficiently close initial condition remains in $\X_G$ and converges exponentially to a point of $\mathcal O^\star$.
\end{theorem}
\begin{proof}
Proposition~\ref{prop:conservation} establishes invariance. Along solutions,
\begin{equation}
\dot V=-\norm{\nabla V}^2\le0.
\end{equation}
At any $q\in\mathcal O^\star$ the angle errors vanish, so
\begin{equation}\label{eq:Hessian}
\nabla^2V(q)=R_D^\T(q)^\top W R_D^\T(q).
\end{equation}
Its kernel is exactly $\calS(q)$. On the tangent space of the manifold, the centroid constraint removes translations and the norm constraint removes scaling. The remaining kernel consists of rotations about $\bar p_0$ and equals $T_q\mathcal O^\star$. Thus the Hessian restricted to a normal complement of the orbit within the manifold is positive definite.

Since $p^\star$ affinely spans $\R^3$, the $SO(3)$ action on the
compact orbit is free. The normal Hessian in~\eqref{eq:Hessian}
therefore has a uniformly positive smallest eigenvalue on
$T_q\Sigma_{\bar p_0,\rho_0}\cap (T_q\mathcal O^\star)^\perp$ as
$q$ ranges over the orbit. A smooth tubular neighborhood exists
\cite{lee2013}; Taylor estimates in its normal coordinates,
uniform by compactness, give constants $a,b,c,C>0$ in a
sufficiently small tube such that
\begin{align}
a\,\dist(p,\mathcal O^\star)^2&\le V(p)\le b\,\dist(p,\mathcal O^\star)^2,\nonumber\\
\norm{\nabla V(p)}^2&\ge cV(p),\qquad
\norm{\nabla V(p)}\le C\sqrt{V(p)}.
\end{align}
The gradient is tangent to the manifold by its invariants. A sufficiently small invariant sublevel neighborhood therefore satisfies $\dot V\le-cV$, proving exponential decay of the orbit distance. The last gradient bound makes $\int_t^\infty\norm{\dot p(s)}\,ds$ finite and exponentially decaying. Hence the trajectory converges to a single point of the orbit at an exponential rate. Since $\X_G$ is open and the target orbit is compact, the tube can be chosen with closure in $\X_G$, ensuring admissibility for all future times.
\end{proof}

Theorem~\ref{thm:control} gives local exponential convergence on a manifold with fixed centroid and scale, as in the local stabilization of infinitesimally rigid distance formations~\cite{krick2009}. For a GSDAR target, the zero-error set is one proper-similarity orbit. The basin of attraction depends on the other critical points of~\eqref{eq:potential}.

The smallest positive eigenvalue $\lambda_+$ of the Hessian in~\eqref{eq:Hessian} sets the slowest linearized decay rate orthogonal to the target orbit. Along its eigenvector, shape error decays as $e^{-\lambda_+t}$ and the quadratic potential as $e^{-2\lambda_+t}$. Index sets with the same measurement information can change this eigenvalue because an invertible row transformation need not preserve singular values. Also $R_D(\lambda p)=\lambda^{-1}R_D(p)$, so with unchanged weights the Hessian rates scale as $\lambda^{-2}$. The transient rate therefore depends on formation scale even though the measurements are scale invariant.

\section{Numerical Examples}\label{sec:numerical}
We examine the ambiguity and conditioning of reconstruction, then compare formation trajectories under two index sets that determine the same SDA data. All computations use the analytic matrix~\eqref{eq:row}. The examples below specify the test geometries, random seeds, and integration settings.

\subsection{Exact Ambiguity and Near-Degenerate Reconstruction}
For the four configurations~\eqref{eq:counterbase}--\eqref{eq:counterextra}, all selected circle-valued measurements agree to floating-point precision. The four selected SDA rigidity matrices have rank eight, as predicted by Theorem~\ref{thm:counter}. Their normalized centered Gram matrices are distinct, confirming that full differential rank does not exclude non-similar realizations.

\begin{figure}[tb]
\centering
\includegraphics[width=.98\columnwidth]{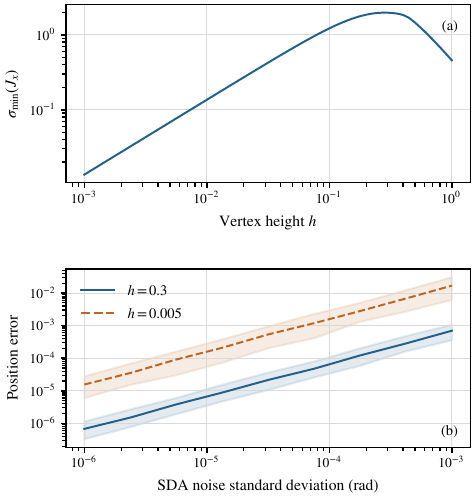}
\caption{Conditioning and noisy reconstruction of a triangular attachment. (a) The smallest singular value of the exact new-vertex Jacobian decreases near the coplanar limit. (b) Position errors under independent Gaussian SDA noise. Curves show medians, and shaded bands show the 10th--90th percentiles over 300 trials per level. The anchor edge $ab$ has unit length.}\label{fig:conditioning}
\end{figure}

To examine triangular reconstruction, fix anchors
\begin{equation}
p_a=(0,0,0),\quad p_b=(1,0,0),\quad p_c=(0.2,0.9,0),
\end{equation}
and use $p_x=(0.35,0.25,h)$. Figure~\ref{fig:conditioning}(a) plots $\sigma_{\min}(J_x)$ for 61 logarithmically spaced heights from $10^{-3}$ to $1$. Although every positive-height case satisfies Theorem~\ref{thm:extension}, conditioning degrades as the vertex approaches the anchor plane.

For $h=0.3$ and $h=0.005$, perturb the three anchor SDAs by independent zero-mean Gaussian noise. Use nine standard deviations from $10^{-6}$ to $10^{-3}$ radians and 300 trials at each level, with random seed 2026. Reconstruct by the side-normal rotation and solution of the three plane equations in~\eqref{eq:Rodrigues}--\eqref{eq:planeintersection}. Figure~\ref{fig:conditioning}(b) reports the median and 10th--90th percentiles of the position error in units of the unit anchor edge. The observed sensitivity is consistent with
$\mathrm dp_x=J_x^{-1}\mathrm d\alpha$: nondegeneracy guarantees
uniqueness, while the smallest singular value controls local
noise amplification. In the local linearization, SDA error
covariance $\Sigma_\alpha$ induces
$\operatorname{Cov}(\delta p_x)\simeq
J_x^{-1}\Sigma_\alpha J_x^{-\top}$.
The plotted trials assume independent SDA errors; bearings
shared across several measurements can instead produce
correlated errors.

\subsection{Formation of a Regular Octahedron}
The desired formation is a regular octahedron of unit circumradius: agents $1,3,2,6$ form its equatorial square, while agents 4 and 5 occupy the upper and lower apices. The physical graph starts from $K_4[1,2,3,4]$ and attaches vertex 5 to face $123$ and vertex 6 to face $124$. The desired coordinate matrix is
\begin{equation}\label{eq:Pstar}
P^\star=\begin{bmatrix}
-1&0&0\\1&0&0\\0&1&0\\0&0&1\\0&0&-1\\0&-1&0
\end{bmatrix}.
\end{equation}
The physical graph contains the internal edge $12$ and omits the octahedral hull edge $56$. Its three construction tetrahedra are nondegenerate, so the 3-tree construction applies. The hull shown in the spatial plots serves as a shape reference.

\begin{figure}[tb]
\centering
\includegraphics[width=.98\columnwidth]{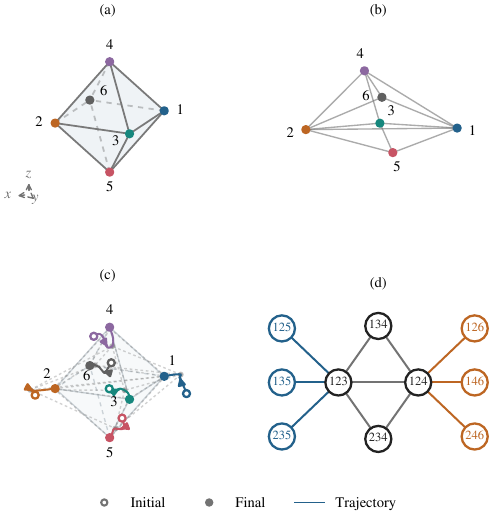}
\caption{Regular octahedral formation. (a) Desired shape: equatorial square $1,3,2,6$ and apices $4,5$. (b) Distorted initial configuration with physical edges. (c) Trajectories with arrows, open initial and filled final markers; faint dashed edges show intermediate formations at $t=5$ and $50$ s. Panels (a)--(c) share one projection and scale; one constant terminal-alignment rotation is applied to the entire trajectory. Translucent facets show the octahedral hull. (d) Selected SDA index graph: gray root edges and blue/orange attachment edges for agents 5/6. Nodes represent triangular faces.}\label{fig:formation}
\end{figure}

Let $A=123$, $B=124$, $C=134$, and $D=234$. The root indices are $AB,AC,AD,BC,BD$. The three measurements for agent 5 join face $123$ to faces $125,135,235$; those for agent 6 join face $124$ to faces $126,146,246$. Figure~\ref{fig:formation}(d) displays exactly these eleven selected constraints. Thus $m=11=3n-7$, and at the desired configuration,
\begin{equation}
\rank R_D(P^\star)=11,\qquad \sigma_{\min}(R_D(P^\star))=0.334584.
\end{equation}
A proper rotation, translation, and positive scale change leave the circle-valued data unchanged to $2.3\times10^{-16}$. An overall reflection preserves the cosine components and reverses the sine components, as predicted by Proposition~\ref{prop:invariance}.

Set all weights to one and initialize the agents with anisotropic stretching, shear, and individual vertex perturbations. Define
\begin{equation}
M_0=\begin{bmatrix}1.60&0.55&-0.10\\0.15&0.60&0.35\\0.25&-0.20&0.85\end{bmatrix},
\end{equation}
and generate independent Gaussian entries of $\delta$ with standard deviation $0.30$ and random seed 21. Center and normalize the perturbed coordinates:
\begin{equation}\label{eq:initialocta}
Z_0=H_c(P^\star M_0^\top+\delta),\qquad
P(0)=\frac{\sqrt{6}}{\norm{Z_0}}Z_0.
\end{equation}
This initialization has the target centroid and centered norm, while its shape is substantially distorted. The initial RMS SDA error is $94.04^\circ$, and its normalized shape error is $0.584$. Integrate~\eqref{eq:controller} over $[0,200]$ seconds using DOP853 with relative tolerance $10^{-10}$ and absolute tolerance $10^{-12}$. Record every $0.025$ s on $[0,5]$ and every $0.1$ s thereafter, giving 2151 samples and resolving the early curved trajectories.

To assess shape convergence with fixed centroid and scale, let $\rho_0=\norm{H_cP(0)}$, $\rho^\star=\norm{H_cP^\star}$, and $\widetilde P^\star=(\rho_0/\rho^\star)H_cP^\star$. Define
\begin{equation}\label{eq:shapeerror}
e_{\rm shape}(t)=\frac{1}{\rho_0}\min_{Q\in\SO}
\norm{P(t)-\one\bar p(0)^\top-\widetilde P^\star Q}.
\end{equation}
The minimization is solved by orientation-preserving orthogonal Procrustes alignment. Translation and scale are fixed by their initial values; only rotation is optimized in this error metric.

\begin{figure}[tb]
\centering
\includegraphics[width=.98\columnwidth]{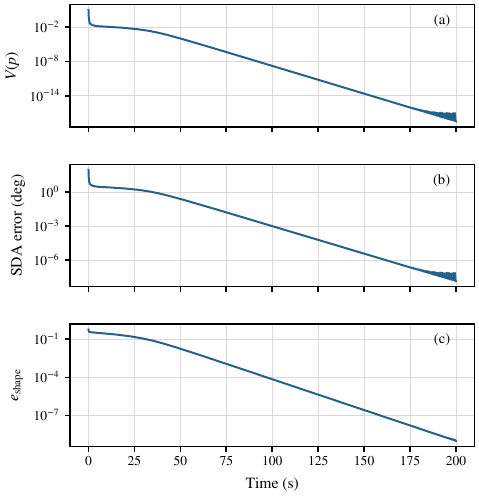}
\caption{Convergence from the distorted configuration to the regular octahedron under the analytic SDA gradient. (a) Circle-valued potential, evaluated using squared measurement differences. (b) Root-mean-square signed-angle error. (c) Shape error after proper-rotation alignment with fixed centroid and scale. The terminal values in (a) and (b) are at numerical resolution.}\label{fig:convergence}
\end{figure}

Figures~\ref{fig:formation} and~\ref{fig:convergence} show the trajectories and errors; Table~\ref{tab:results} reports their initial and final values. Net agent displacements range from $0.455$ to $0.705$ target circumradii. The maximum centroid drift is $4.1\times10^{-16}$ and the maximum relative centered-norm drift is $6.5\times10^{-14}$, consistent with Proposition~\ref{prop:conservation} up to integration error. The smallest recorded triangular-clique area is $0.1400$.

We evaluate $V=\frac12\sum_\sigma\norm{d_\sigma-d_\sigma^\star}^2$ to avoid cancellation near zero error. The terminal oscillations of the potential and angular error are at numerical resolution.

\begin{table}[t]
\caption{Six-agent formation errors}\label{tab:results}
\centering
\begin{tabular}{@{}lrr@{}}\toprule
Quantity&$t=0$&$t=200$ s\\\midrule
Potential $V$&$1.003\times10^{1}$&$3.19\times10^{-19}$\\
RMS SDA error (deg)&$94.040$&$1.38\times10^{-8}$\\
Normalized shape error&$5.839\times10^{-1}$&$9.75\times10^{-10}$\\\bottomrule
\end{tabular}
\end{table}

\subsection{Index Substitution and Local Convergence}
\begin{figure}[tb]
\centering
\includegraphics[width=.98\columnwidth]{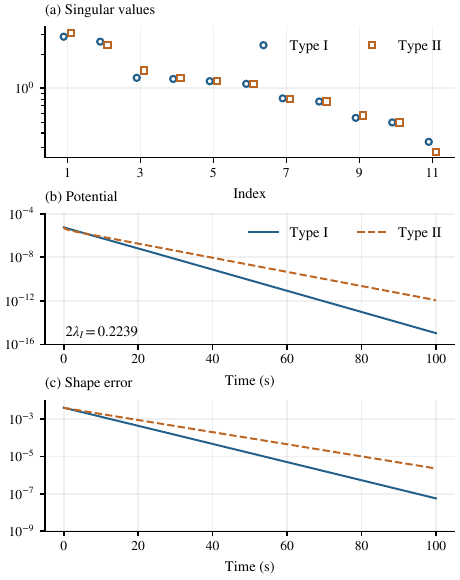}
\caption{Information-preserving index substitution and local dynamics on the same six-agent target. (a) Both direct rigidity matrices have eleven nonzero singular values; markers are slightly offset horizontally for visibility. (b) Potentials from the same small shape perturbation; the Type-I decay agrees with its predicted local decay rate. (c) Proper-rotation-aligned shape errors with fixed centroid and scale. The two selections with the same measurement information produce different conditioning and convergence rates.}\label{fig:indexvalidation}
\end{figure}

To test the local rate prediction, use the target~\eqref{eq:Pstar} and compare the eleven direct Type-I indices with their Type-II substitute. For agent 5's attachment, replace $AB=(123,124)$ by $BE=(124,125)$, retaining $AE=(123,125)$ and all other indices as in Theorem~\ref{thm:HII}. Both analytic matrices have rank eleven, and the maximum component residual in~\eqref{eq:HIIrows} is below $10^{-14}$. Their smallest squared singular values are
\begin{equation}
\lambda_{+,\rm I}=0.1119463,\qquad
\lambda_{+,\rm II}=0.0747832.
\end{equation}
Figure~\ref{fig:indexvalidation}(a) shows all eleven singular values. The substitution preserves the set of configurations with identical
measurements but changes the conditioning of
$R_D^\top W R_D$ (here $W=I$). Thus information equivalence
does not imply equal nonzero Hessian eigenvalues or identical
local gradient convergence rates.

Let $v$ be a unit eigenvector of $R_{\rm I}^\top R_{\rm I}$ for its smallest positive eigenvalue, reshaped into a $6\times3$ matrix. Set $Z=H_c(P^\star+0.01v)$ and $P_0=\sqrt6Z/\norm{Z}$. Apply both controllers from this same initial condition with unit weights, DOP853, and the tolerances used above, sampling every $0.1$ s on $[0,100]$. The Type-I potential's logarithmic slope on $[20,80]$ is approximately $-0.2239$, agreeing with the linearized prediction $-2\lambda_{+,\rm I}=-0.2238926$. The Type-II selection converges more slowly for this perturbation, consistent with its smaller minimum positive Hessian eigenvalue. The terminal normalized shape errors are $5.69\times10^{-8}$ and $2.27\times10^{-6}$, respectively.

The sampled local trajectories retain absolute construction-volume determinants above $1.99$ and smallest direct singular values above $0.331$ (Type I) and $0.271$ (Type II), consistent with the local regime of Theorem~\ref{thm:control}. In the larger-deformation run, the determinant of tetrahedron
$1235$ changes from $+0.2206$ to approximately $-2$.
A dense-output check locates its coplanar crossing at
$t\simeq0.00166664$ s. All physical triangular faces remain
noncollinear at that instant, so the SDA measurements are
well defined. Nevertheless, the three side-face normals of
$1235$ are then parallel or antiparallel to the anchor normal;
$N_5$ in~\eqref{eq:planeintersection} has rank one. Because
$\Lambda_5$ remains invertible away from the three hinge lines,
\eqref{eq:Jextension} gives $\rank J_5=1$, a loss of two
independent rows. The full eleven-row Type-I matrix has
numerical rank nine at the crossing (the other construction
blocks retain full rank). Hence loss of the construction rank
condition is distinct from loss of SDA admissibility; the
local stability claim of Theorem~\ref{thm:control} does not
require rigidity at every point of a large-deformation
trajectory.

\section{Conclusion}\label{sec:conclusion}
This paper developed infinitesimal and global rigidity theory for
selected, orientation-aware dihedral constraints on
three-dimensional graph frameworks. An analytic rigidity matrix
and rank criterion describe local rigidity, while an exact
multiple-realization example shows why global determination
also depends on index selection. Five selected tetrahedral SDAs
and three anchor-face SDAs per triangular extension give a
minimal globally determining set of $3n-7$ measurements.
Physically labeled Henneberg constructions organize the direct
and derived measurements into Laman augmented index graphs,
providing \emph{constructive sufficient certificates}, not an
unrestricted Laman characterization. Common-edge gluing
extends the class beyond spanning 3-trees. An SDA potential
provides local exponential shape stabilization under the
metric information required for exact-gradient evaluation;
information-equivalent index selections can exhibit different
conditioning and local rates.

A general combinatorial characterization of selected SDA
rigidity, broader graph constructions, conditioning-aware
measurement selection, and bearing-only or SDA-only control
under restricted sensing remain open questions.

\section*{Acknowledgment}
OpenAI's ChatGPT~\cite{OpenAIChatGPT2026} was used to assist with drafting and editing mathematical exposition in Sections I--VII, the appendices, and Supplementary Material, as well as with figure preparation and numerical code. The author is responsible for the final content and its verification.

\let\regularsection\section
\appendices
\section{Tetrahedral Reconstruction and Proof of Theorem~\ref{thm:seed}}\label{app:seed}
We prove the tetrahedral reconstruction result by completing the outward-normal Gram matrix and recovering the tetrahedron from its supporting planes.

\begin{lemma}[Outward-normal closure]\label{lem:normals}
Let $\mu_1,\ldots,\mu_4$ be the outward unit normals of a nondegenerate tetrahedron, and let $A_i>0$ be its face areas. Every three normals are linearly independent and
\begin{equation}\label{eq:closure}
\sum_{i=1}^4A_i\mu_i=0.
\end{equation}
Their Gram matrix $M=[\mu_i^\top\mu_j]$ satisfies
\begin{equation}\label{eq:normalgram}
M\succeq0,\qquad\rank M=3,\qquad\ker M=\operatorname{span}\{A\},\quad A>0.
\end{equation}
\end{lemma}
\begin{proof}
Any three faces meet at a vertex. The three incident edge directions are independent, and the face normals are proportional to their reciprocal directions, so they are independent. To verify closure directly, place the common vertex at zero and write the other vertices as $x,y,z$, with $\det[x,y,z]>0$. The three adjacent outward area vectors are $-y\times z/2$, $-z\times x/2$, and $-x\times y/2$. The remaining one is $(y-x)\times(z-x)/2$. Their sum vanishes. The opposite orientation gives the same closure after the corresponding sign changes. Equation~\eqref{eq:normalgram} now follows from the normal rank and the positive area dependence.
\end{proof}

\begin{lemma}[Unique positive Gram completion]\label{lem:completion}
Any five of the six off-diagonal entries of a nondegenerate tetrahedron's outward-normal Gram matrix determine the remaining entry uniquely under~\eqref{eq:normalgram}. The admissible entry is a simple root of its Schur-complement equation.
\end{lemma}
\begin{proof}
Relabel the faces so the unknown entry is $m_{12}=x$. Partition
\begin{equation}
M(x)=\begin{bmatrix}1&r(x)^\top\\r(x)&C\end{bmatrix},\qquad
r(x)=xe_1+r_0.
\end{equation}
Lemma~\ref{lem:normals} gives $C\succ0$. The rank-three positive-semidefinite condition is equivalent to
\begin{equation}\label{eq:schur}
f(x)=1-r(x)^\top C^{-1}r(x)=0.
\end{equation}
At a root, a null vector with first component one is $v(x)=(1,-C^{-1}r(x))^\top$. Set
\begin{equation}
\alpha=e_1^\top C^{-1}e_1>0,\quad\beta=e_1^\top C^{-1}r_0,\quad x_0=-\beta/\alpha.
\end{equation}
The second component is $v_2(x)=-\alpha(x-x_0)$. The two roots of the concave quadratic~\eqref{eq:schur} are symmetric about $x_0$, so their second null-vector components have opposite signs. At most one root can have a strictly positive null vector. The actual tetrahedron supplies such a root. A double root would have $x=x_0$ and $v_2=0$, contradicting positivity. This proves both uniqueness and simplicity.
\end{proof}

\begin{lemma}[Reconstruction from outward normals]\label{lem:support}
Two nondegenerate labeled tetrahedra with the same outward unit normals differ by a translation and a positive scaling.
\end{lemma}
\begin{proof}
Let the normal matrix $N\in\R^{4\times3}$ have rows $\mu_i^\top$, and write the two tetrahedra as $Nx\le h$ and $Nx\le\widehat h$. By Lemma~\ref{lem:normals}, $\im N=A^\perp$ for a vector $A>0$. For an interior point $x_0$, $h-Nx_0>0$, giving $A^\top h>0$. Likewise $A^\top\widehat h>0$. Define
\begin{equation}
\lambda=\frac{A^\top\widehat h}{A^\top h}>0.
\end{equation}
Then $\widehat h-\lambda h\in A^\perp=\im N$, so $\widehat h=\lambda h+Nt$ for some $t$. The map $x\mapsto\lambda x+t$ transforms all four halfspaces and hence the tetrahedron and its labeled vertices as required.
\end{proof}

\subsection{Proof of the Five-SDA Tetrahedral Result}
\begin{proof}
For increasing vertex labels, number the faces so that face $i$ is opposite vertex $i$. With $\Delta=\det[p_2-p_1,p_3-p_1,p_4-p_1]$, the canonical and outward normals satisfy
\begin{equation}
\mu_i=\operatorname{sign}(\Delta)(-1)^{i+1}\nu_{F_i}.
\end{equation}
Although the individual switching signs depend on the tetrahedron's handedness, their pairwise products depend only on labels. Hence the five measured cosines determine five entries of $M$. Lemma~\ref{lem:completion} recovers the sixth. A Gram factorization determines the outward normals up to a common $Q\in O(3)$; Lemma~\ref{lem:support} then determines the tetrahedron up to translation, positive scaling, and $Q$.

Every tetrahedral SDA has nonzero sine, because coplanar adjacent faces would make the tetrahedron degenerate. Equality of the five signed measurements therefore excludes $\det Q=-1$ by Proposition~\ref{prop:invariance}. A comparison configuration in $\X_{K_4}$ is itself noncoplanar because its selected sine components are nonzero. Thus the argument covers the full comparison domain.

For the differential assertion, global injectivity alone is insufficient. We establish a smooth local inverse. Since the selected sines are nonzero, their cosines are locally invertible functions of the angular coordinates. The missing Gram entry varies smoothly by the simple-root property in Lemma~\ref{lem:completion}. A Cholesky factorization of $C\succ0$ and a linear solve recover a smooth normal representative. Translate the intersection of three supporting planes to zero and scale the fourth positive plane offset to one. Each vertex is then obtained by solving three independent plane equations. All these operations are smooth. Fixing the handedness and the gauge~\eqref{eq:gauge} gives a smooth inverse on the five-dimensional similarity slice. If $\Psi$ denotes this inverse and $\Theta$ the five-angle map on the slice, differentiating $\Psi\circ\Theta=\operatorname{id}$ gives $D\Psi\,D\Theta=I_5$. Hence $D\Theta$, and therefore the selected rigidity matrix, has rank five.
\end{proof}

\section{Construction of Multiple Regular SDA Realizations}\label{app:counter}
This appendix supplies the constructive proof of Theorem~\ref{thm:counter}. We exhibit four realizations with identical values of eight selected circle-valued SDAs, including their signs, and a nonsingular Jacobian at each branch. The ambiguity is related to the multiple-ray realizations of the perspective-three-point problem~\cite{gao2003}.

Fix the root tetrahedron
\begin{align}\label{eq:counterbase}
p_1&=(0,0,0),&p_2&=(1,0,0),\nonumber\\
p_3&=(1/2,\sqrt3/2,0),&p_4&=(0,0,1),
\end{align}
and select the five canonical root SDAs $AB,AC,AD,BC,BD$, with
$A=123$, $B=124$, $C=134$, and $D=234$. For the oriented hinges
$12,13,23,14,24$, respectively, their exact circle data $(c,s)$ are
$(0,1)$, $(0,1)$, $(\sqrt{21}/7,2\sqrt7/7)$,
$(1/2,\sqrt3/2)$, and $(-\sqrt7/7,\sqrt{42}/7)$.
Connect vertex $5$ to $1,2,3$, but select the three additional measurements
\begin{equation}\label{eq:counterindices}
\theta_{51}^{2\to3},\qquad\theta_{52}^{3\to1},\qquad\theta_{53}^{1\to2}.
\end{equation}
All three hinges now pass through the unknown point. Define
\begin{equation}\label{eq:counterpoints}
x=\left(\frac12,\frac{\sqrt3}{6},\frac{\sqrt{15}}3\right),\quad
\widehat x=\left(-\frac14,-\frac{\sqrt3}{12},\frac{\sqrt{15}}6\right).
\end{equation}
Two further points are
\begin{equation}\label{eq:counterextra}
x^{(3)}=\left(\frac54,-\frac{\sqrt3}{12},\frac{\sqrt{15}}6\right),\quad
x^{(4)}=\left(\frac12,\frac{2\sqrt3}{3},\frac{\sqrt{15}}6\right).
\end{equation}
Keep vertices $1$--$4$ fixed and place vertex 5 at each of $x,\widehat x,x^{(3)},x^{(4)}$.

\begin{proof}[Verification of the construction]
The distances from $x$ to $p_1,\allowbreak p_2,\allowbreak p_3$ are all $\sqrt2$, whereas those from $\widehat x$ are $1/\sqrt2,\sqrt2,\sqrt2$. The anchor triangle is equilateral with unit sides. In both cases the three unit rays from the new point to the anchors have pairwise inner product $3/4$. The two new points lie on the same side of the anchor plane, so the ray triples have the same orientation. Direct substitution in~\eqref{eq:measurement} gives, for each of~\eqref{eq:counterindices},
\begin{equation}\label{eq:countercs}
c=3/7,\qquad s=-2\sqrt{10}/7.
\end{equation}
The root data are unchanged, proving equality of all eight measurements.

Let $a=\sqrt{10}/14$, $b=\sqrt{30}/42$, and $c=\sqrt6/21$. Formula~\eqref{eq:row} gives the new-point Jacobians
\begin{equation}\label{eq:counterJ}
\begin{aligned}
J(x)&=\begin{bmatrix}-a&-b&c\\a&-b&c\\0&2b&c\end{bmatrix},\\
J(\widehat x)&=\begin{bmatrix}2a&2b&2c\\a/2&-19b/2&-c/2\\-9a/2&11b/2&-c/2\end{bmatrix}.
\end{aligned}
\end{equation}
Their determinants are
\begin{equation}
\det J(x)=\frac{5\sqrt2}{343},\qquad
\det J(\widehat x)=-\frac{50\sqrt2}{343}.
\end{equation}
Both are nonzero. A rotation by $2\pi/3$ about the vertical line through the anchor centroid cycles $\widehat x,x^{(3)},x^{(4)}$ and cyclically permutes the three anchors. Their three selected values are identical, so this operation preserves the data. The corresponding Jacobians differ by proper coordinate rotations and cyclic row permutations, preserving the nonzero determinant at $\widehat x$. The root has five independent rows; the block argument~\eqref{eq:rankblock} proves rank eight at all four points.

Any labeled similarity between two of these configurations fixes the four noncoplanar root points and hence is the identity, contradicting their distinct fifth vertices. Apply the implicit function theorem at each of the four nonsingular new-point Jacobians, treating the anchor coordinates and the three SDA values as parameters. Choose disjoint neighborhoods of the four points and intersect their parameter neighborhoods. Four distinct branches persist there. The root's five measurements also provide smooth local shape coordinates by Theorem~\ref{thm:seed}. Thus the ambiguity persists under perturbations of the full selected data, not only at the symmetric anchor geometry.
\end{proof}

\begin{figure}[tb]
\centering
\includegraphics[width=.98\columnwidth]{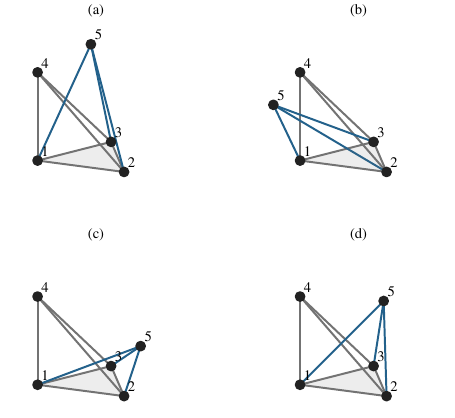}
\caption{Four regular, pairwise non-similar realizations of the same eight selected signed measurements. Each panel fixes the same root vertices $1$--$4$ and assigns vertex 5 one of the four positions in~\eqref{eq:counterpoints} and~\eqref{eq:counterextra}. The common anchor triangle is shaded; all fifth vertices lie above it. All four rigidity matrices have rank eight. }\label{fig:counter}
\end{figure}

Figure~\ref{fig:counter} shows four regular realizations in the set of configurations with the selected measurements. Their physical 3-tree also admits the globally determining anchor-face selection of Theorem~\ref{thm:3tree}. Thus the same physical graph supports both globally determining and ambiguous full-rank selections.

\section{Common-Edge Assemblies and Necessary Graph Conditions}\label{app:gluing}
\begin{theorem}[One-SDA common-edge gluing]\label{thm:gluing}
Let two GSDAR subframeworks share exactly two vertices $i,j$, with $p_i\ne p_j$, and let $ij$ be an edge in both graphs. Choose a nondegenerate incident face $ijk$ in the first and $ijl$ in the second. Their internal data together with $d_{ij}^{k\to l}$ make the union GSDAR. If both subframeworks are ISDAR, so is the union. If their internal sets are minimally ISDAR, the combined set remains minimally ISDAR.
\end{theorem}
\begin{proof}
Use the first block's global rigidity to align an equal-data configuration with the target on that block. The second block is determined up to a proper similarity. Because its two shared vertices are already fixed, its scale is one and its remaining freedom is exactly a rotation about the line $p_ip_j$. A rotation by $\beta$ changes the bridge SDA by $\beta$ modulo $2\pi$. Equal bridge data force $\beta=0$ modulo $2\pi$, proving global uniqueness.

For the infinitesimal assertion, subtract the similarity motion of the first block so that all its velocities vanish. The second block has a velocity field $v+\omega\times p_a+\alpha p_a$. At the two shared vertices this field is zero, whence
\begin{equation}
\omega\times(p_j-p_i)+\alpha(p_j-p_i)=0.
\end{equation}
Taking an inner product with $p_j-p_i$ gives $\alpha=0$, and then $\omega=\beta u_{ij}$. The bridge SDA derivative equals $\beta$, so it too vanishes only when $\beta=0$. Thus the union is ISDAR. If $n=n_A+n_B-2$, the number of selected measurements is
\begin{equation}
(3n_A-7)+(3n_B-7)+1=3n-7,
\end{equation}
which proves minimality.
\end{proof}

Once the two blocks have been reconstructed with their orientation information, the bridge SDA fixes their remaining relative rotation, including at phase zero or $\pi$.

\begin{figure}[tb]
\centering
\includegraphics[width=.60\columnwidth]{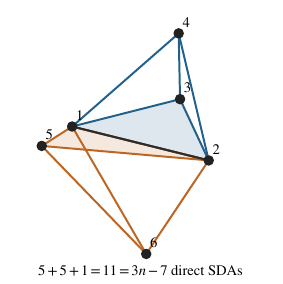}
\caption{A common-edge assembly outside the spanning-3-tree class. Two tetrahedra share only the hinge $12$. Five internal SDAs in each block determine its shape; one bridge SDA between faces $123$ and $125$ fixes the relative hinge rotation. The physical graph has eleven edges and six vertices.}\label{fig:gluing}
\end{figure}

\begin{example}[A rigid framework without a spanning 3-tree]\label{ex:gluing}
Take $K_4[1,2,3,4]$ and $K_4[1,2,5,6]$, select five internal SDAs in each, and add $\theta_{12}^{3\to5}$; see Fig.~\ref{fig:gluing}. Theorem~\ref{thm:gluing} gives a minimally ISDAR and GSDAR six-vertex framework with eleven direct SDAs. Its physical graph has only $6+6-1=11$ edges, fewer than the twelve required by a six-vertex 3-tree. It therefore contains no spanning 3-tree. The pair $\{1,2\}$ is a vertex separator, so physical three-connectivity is not necessary either.
\end{example}

\balance
\begin{proposition}[Necessary physical-graph conditions]\label{prop:necessary}
In the triangle-clique model, a locally SDA-rigid or ISDAR affinely spanning framework has a connected physical graph without cut vertices, and every physical vertex has degree at least three.
\end{proposition}
\begin{proof}
Disconnected components can be translated independently. At a cut vertex, triangles in different branches share at most that vertex, so there is no cross-branch SDA. A small positive scaling of one branch about the cut vertex preserves all available measurements and changes the relative shape. Both constructions provide nontrivial local and infinitesimal motions.

A vertex of degree zero or one belongs to no triangle. A degree-two vertex either belongs to no triangle, or belongs only to the triangle formed with its two neighbors. In the latter case its only possible SDA incidences use the edge between those neighbors as hinge. Moving the vertex within its triangle plane, without crossing that hinge, preserves the canonical face normal and every available SDA. This is nontrivial: affine spanning supplies three noncollinear fixed vertices outside this single-vertex motion. Thus none of these cases is rigid.
\end{proof}

\input{main.bbl}

\input{supplement.tex}
\end{document}

%% file: main.bbl

%% file: supplement.tex
\clearpage
\nobalance
\markboth{Supplementary Material}{Wan: Signed Dihedral-Angle Rigidity}
\let\section\regularsection
\setcounter{section}{0}
\setcounter{equation}{0}
\setcounter{theorem}{0}
\renewcommand{\thesection}{S.\Roman{section}}
\renewcommand{\thesectiondis}{\thesection.}
\renewcommand{\theequation}{S\arabic{equation}}
\renewcommand{\thetheorem}{S\arabic{theorem}}
\renewcommand{\theHsection}{supp.\arabic{section}}
\renewcommand{\theHequation}{supp.\arabic{equation}}
\renewcommand{\theHtheorem}{supp.\arabic{theorem}}
\renewcommand{\baselinestretch}{1.055}\normalsize
\twocolumn[{%
  \pdfbookmark[1]{Supplementary Material}{supplement}
  \begin{center}
    {\huge Supplementary Material for\\[3pt]
    Signed Dihedral-Angle Rigidity of\\[3pt]Three-Dimensional Graphs\par}
    \vspace{8pt}
    {\large Changhuang Wan\par}
  \end{center}
  \vspace{14pt}
}]
\makeatletter
\def\toclevel@section{2}
\def\toclevel@subsection{3}
\makeatother
\hypersetup{bookmarksdepth=3}
\balance
This supplement gives the normalized-Gram characterization of global SDA rigidity and the equivalence of complete SDA and bearing data. Notation and references without an S prefix follow the main paper.

\section{A Global Gram Characterization}\label{sec:global}
For arbitrary $\T$, global uniqueness requires a condition on the full set of configurations with the same measurements. Let $P\in\R^{n\times3}$ have rows $p_i^\top$, and define
\begin{equation}\label{eq:normalizedGram}
H_c=I_n-\frac1n\one\one^\top,\qquad
X_p=\frac{H_cPP^\top H_c}{\tr(H_cPP^\top H_c)}.
\end{equation}
This removes translation and positive scaling, while retaining shape up to an orthogonal transformation.

For $\sigma=(i,j;k,l)$, let $e_i$ be the $i$th standard basis vector of $\R^n$ and set
\begin{equation}
E_\sigma=[e_j-e_i,\ e_k-e_i,\ e_l-e_i],\quad
K_{\sigma\tau}(X)=E_\sigma^\top XE_\tau.
\end{equation}
Writing $K_{\sigma\sigma}=(k_{ab})$, define
\begin{align}
U_\sigma&=k_{11}k_{23}-k_{12}k_{13},\nonumber\\
V_{\sigma k}&=k_{11}k_{22}-k_{12}^2,\quad
V_{\sigma l}=k_{11}k_{33}-k_{13}^2,\nonumber\\
\mathcal C_\sigma(X)&=U_\sigma/\sqrt{V_{\sigma k}V_{\sigma l}}.
\end{align}
The final expression is the projected SDA cosine when the participating faces are nondegenerate.

If all selected target sines vanish, Proposition~\ref{prop:invariance} already excludes GSDAR for an affinely spanning target. Otherwise fix $\sigma_0\in\T$ with $s_{\sigma_0}(p)\ne0$. Define $\mathfrak F_\T(p)$ as the set of symmetric matrices satisfying
\begin{subequations}\label{eq:gramfeasible}
\begin{align}
&X\succeq0,\quad X\one=0,\quad\tr X=1,\quad\rank X=3,\label{eq:gramrank}\\
&\mathcal C_\sigma(X)=c_\sigma(p),\qquad \sigma\in\T,\\
&s_\sigma(p)s_{\sigma_0}(p)\det K_{\sigma\sigma_0}(X)>0
\quad\text{if }s_\sigma(p)\ne0,
\end{align}
\end{subequations}
together with positive squared lengths on every physical edge and positive squared areas on every face in $\F(G)$. These domain conditions, expressed through Gram entries, ensure that a factor of $X$ belongs to $\X_G$.

\begin{theorem}[Global Gram characterization]\label{thm:gram}
For an affinely spanning $p\in\X_G$ with a nonzero selected sine,
\begin{equation}\label{eq:gramunique}
(G,p,\T)\text{ is GSDAR}\quad\Longleftrightarrow\quad
\mathfrak F_\T(p)=\{X_p\}.
\end{equation}
\end{theorem}
\begin{proof}
Factor $X=ZZ^\top$, where row $i$ of $Z$ is $z_i^\top$, and put $A_\sigma=Z^\top E_\sigma$, $\Delta_\sigma=\det A_\sigma$. Then
\begin{equation}\label{eq:mixedgram}
K_{\sigma\tau}=A_\sigma^\top A_\tau,\qquad
\det K_{\sigma\tau}=\Delta_\sigma\Delta_\tau.
\end{equation}
For $A_\sigma=[a,b,c]$, the cross-product identities yield
\begin{align}\label{eq:gramcs}
c_\sigma&=\frac{\norm{a}^2(b^\top c)-(a^\top b)(a^\top c)}{\norm{a\times b}\norm{a\times c}},\nonumber\\
s_\sigma&=\frac{\norm{a}\det[a,b,c]}{\norm{a\times b}\norm{a\times c}}.
\end{align}
Hence the cosine equals $\mathcal C_\sigma(X)$ and the sine has the sign of $\Delta_\sigma$.

An equal-data configuration, after centering and scale normalization, satisfies every condition in~\eqref{eq:gramfeasible}. Its reference sine is nonzero, so it is necessarily affinely spanning and its Gram rank is three. Thus every equal-data configuration produces a feasible $X$.

Conversely, let $X$ be feasible. Equation~\eqref{eq:gramrank} implies $Z^\top\one=0$ because $\norm{Z^\top\one}^2=\one^\top X\one=0$. The domain inequalities give $z\in\X_G$, and the cosine equalities hold. Since the reference cosine has magnitude less than one, its candidate sine is nonzero. If its sign is opposite to the target, reflect all points once. The mixed-determinant inequalities and~\eqref{eq:mixedgram} then enforce the correct sign for every other nonzero sine. Its magnitude is fixed by $c_\sigma^2+s_\sigma^2=1$. If the target sine is zero, its cosine is $\pm1$, so the candidate sine is also zero. Therefore an appropriately oriented factor has all the target SDAs.

If the framework is GSDAR, this factor is properly similar to $p$, and its normalized Gram matrix must equal $X_p$. Conversely, if $X_p$ is the only feasible matrix, every equal-data configuration has the same centered normalized Gram matrix as $p$. The two factors differ by a common $Q\in O(3)$. Their identical nonzero reference sine excludes an improper $Q$. Restoring the centroid and scale proves membership in $\Sim\cdot p$.
\end{proof}

Minors and positive auxiliary variables for square roots express the rank and orientation conditions as a semialgebraic feasibility problem. Theorem~\ref{thm:gram} reduces global SDA rigidity to uniqueness of its feasible matrix. The constructions in the main paper establish this uniqueness by reconstruction for the corresponding graph classes.

\clearpage
\nobalance
\subsection{Information-Preserving Index Sets}
A selected set is \emph{regular} at $p$ if it preserves the rank of the complete graph-induced matrix:
\begin{equation}
\rank R_D^\T(p)=\rank R_D^{\T_D(G)}(p).
\end{equation}
A set of smallest cardinality with this property is a basis of the row matroid. Its cardinality equals the full available rank, which equals $3n-7$ only if the complete graph-induced framework is ISDAR.

A globally information-preserving set specifies the same configurations in $\X_G$ as the complete index set $\T_D(G)$. Global rigidity holds when this set of configurations is a single proper-similarity orbit. The constructions of Section~\ref{sec:certificates} satisfy both properties.

\section{Complete SDA and Bearing Data}\label{sec:complete}
\begin{theorem}[Complete-data geometric equivalence]\label{thm:complete}
For an affinely spanning $p\in\X_{K_n}$ and any $q\in\X_{K_n}$, the following statements are equivalent:
\begin{enumerate}
\item $D_{\T_D(K_n)}(q)=D_{\T_D(K_n)}(p)$;
\item $B_{K_n}(q)=(I_{|E(K_n)|}\otimes Q)B_{K_n}(p)$ for some $Q\in\SO$;
\item $q\in\Sim\cdot p$.
\end{enumerate}
Moreover,
\begin{equation}
\rank R_D^{\T_D(K_n)}(p)=3n-7,\qquad\rank R_B^{K_n}(p)=3n-4.
\end{equation}
\end{theorem}
\newpage
\begin{proof}
Choose a nondegenerate root tetrahedron in $p$. Each remaining point lies outside at least one of its four face planes: the intersection of all four planes is empty. Attach that point to such a root face. The complete graph supplies all these edges and SDA indices, producing a nondegenerate construction satisfying Theorem~\ref{thm:3tree}. Thus 1 implies 3. The same construction gives the full SDA rank after applying the similarity rank upper bound.

Statement 3 immediately implies 2. To prove that 2 implies 3, rotate $q$ so all complete bearings agree. Fix vertex 1 and write $q_i-q_1=\lambda_i(p_i-p_1)$ with $\lambda_i>0$. Every triangle $1ij$ is noncollinear in $\X_{K_n}$. Its closing edge bearing forces $\lambda_i=\lambda_j$, as in Example~\ref{ex:bearing}. This gives a common positive scale and translation. Its infinitesimal version gives the four-dimensional complete-bearing kernel and the second rank formula. Finally, 3 implies 1 by similarity invariance.
\end{proof}

Complete SDA data therefore recover complete bearings modulo one common proper rotation. For sparse graphs and selected index sets, the corresponding comparison is governed by the information condition~\eqref{eq:rotationcomplete} and its global analogue.